\documentclass[11pt]{article}
\usepackage[margin=1in]{geometry}
\usepackage[T1]{fontenc}
\usepackage{lmodern}
\usepackage{amsmath,amssymb,amsthm,bm,mathtools}
\usepackage{graphicx,xcolor,booktabs}
\usepackage{microtype}
\usepackage{upgreek,tabularx}
\newcolumntype{L}{>{\raggedright\arraybackslash}X}
\usepackage[numbers,sort&compress]{natbib}
\usepackage[colorlinks=true,linkcolor=blue!45!black,citecolor=blue!45!black,urlcolor=blue!45!black]{hyperref}
\usepackage{tikz}
\usepackage{pgfplots}
\usepgfplotslibrary{groupplots}
\pgfplotsset{compat=1.18,reviewplot/.style={axis line style={black!65},tick align=outside,
  tick label style={font=\footnotesize},label style={font=\small},title style={font=\small\bfseries},
  ymajorgrids=true,grid style={black!12},legend cell align=left,legend style={font=\scriptsize,
  draw=none,fill=white,inner sep=2pt}},revsolid/.style={teal!75!black,very thick,mark=none},
  revdash/.style={orange!70!black,thick,dashed,mark=none}}

\hypersetup{pdftitle={Relativistic Time Transfer for Interplanetary Navigation: Foundations, Optical Geometry, and Inverse Problems},pdfauthor={Ali Nayeri},pdfsubject={Invited review published in Time and Space}}
\newcommand{\dd}{\mathrm{d}}
\newcommand{\bx}{\bm x}
\newcommand{\bv}{\bm v}
\newcommand{\bn}{\hat{\bm n}}
\newcommand{\bj}{\bm j}

\title{\bfseries Relativistic Time Transfer\\for Interplanetary Navigation:\\
Foundations, Optical Geometry, and Inverse Problems}
\author{Ali Nayeri\thanks{Corresponding author: \texttt{nayeri@mit.edu}.}\\[2pt]
\small Ordinal Research Institute, Fort Collins, CO 80525, USA}
\date{\normalsize Invited review published in \emph{Time and Space} \textbf{2}(4), 13 (2026)\\[3pt]
\small \href{https://doi.org/10.3390/timespace2040013}{doi:10.3390/timespace2040013}
\quad\textperiodcentered\quad Author version
\quad\textperiodcentered\quad \href{https://creativecommons.org/licenses/by/4.0/}{CC BY 4.0}}

\begin{document}
\maketitle

\begin{abstract}
Deep-space tracking records clock readings, phase counts and arrival-time differences. Inferring a spacecraft trajectory or a gravitational delay requires a model for both endpoint clocks and signal propagation. This review connects gravitational frequency shifts, Shapiro delay, endpoint motion and synchronization to those measurements. A local construction introduces Finsler--Randers optical geometry and identifies the directional part of stationary light time. A one-form can change a coordinate one-way time under clock resynchronization, while its circulation around a closed route is invariant. An Earth--Mars example shows how the same solar field gives an even delay curve and a two-way Doppler signal that changes sign at conjunction. For a finite network, angular coverage can separate a quadrupolar delay from the post-Newtonian parameter \(\gamma\); independent clock offsets can erase that information. Analytical sensitivity curves quantify the roles of timing precision, angular coverage and loop area, with the Cassini experiment providing an observational benchmark. Compact masses and distributed flows illustrate the additional requirements for interpreting a timing residual as a gravitational source.
\end{abstract}


\section{Introduction
}
\label{sec:intro}

Deep-space radiometric tracking measures ranges, integrated Doppler counts, and interferometric delays. Computing a range requires signals exchanged between specified events. A coherent Doppler count compares accumulated phase over a receiving interval, and very-long-baseline interferometry (VLBI) compares arrival times at different stations. Underlying these measurements are the propagation time between worldlines and the clocks or oscillators that tag the events.

Relativity enters these observables in three distinct ways: it
sets the rates of the clocks (gravitational and kinematic time dilation),
it delays and deflects the signal (the Shapiro effect and light bending),
and it constrains what ``simultaneity'' between distant clocks can mean at
all (synchronization conventions and their gauge freedom).

Standard practice runs this machinery in the forward direction: assume a
spacetime metric, compute the null travel time, and correct the tracking
data accordingly~\cite{Moyer2003,ThorntonBorder2000}. This review is
organized around the reverse question:
\begin{quote}
Given many measured travel times, which features of the propagation
geometry and of the gravitational environment are determined by the data,
and which are degenerate with clock offsets, ephemeris uncertainties, or
propagation media?
\end{quote}
The
 question is an inverse problem, and---because time of flight is an
integral along a path---its natural mathematical home is not the spacetime
metric directly but the induced \emph{optical
 length functional} on spatial
paths. In static spacetimes, that functional is Riemannian; in stationary
spacetimes, it is of Randers--Finsler
type~\cite{GHWW2009,Perlick2000,Randers1941}, the sum of a direction-even
length and a direction-odd one-form. On a stationary, prescribed path, reversal separates the reciprocal optical length from the signed line integral. Applying that split to tracking data also requires a model for the endpoint events and clocks.

Three bodies of work connect this inverse problem to existing methods. The \emph{time transfer functions} formalism of
Teyssandier, Le Poncin-Lafitte, and collaborators is the mainstream
machinery for computing range, Doppler, and astrometric observables from a
given metric to high post-Minkowskian
order~\cite{TeyssandierLPL2008,Hees2013}; it answers the forward question
with great generality, whereas this review organizes the \emph{inverse}
question---what the observables determine. The \emph{relativistic
positioning systems} program (emission coordinates; Global Positioning System (GPS)
observables)~\cite{Rovelli2002,Coll2013,Bini2008} constructs
chart-free positioning from signal data and is the closest existing
tradition in spirit to the convention-free observables of
Section~\ref{sec:gauge}, though it does not address the optical-geometry
reconstruction problem. Finally, the mathematical theory of travel-time
tomography has recently reached irreversible Finsler geometries, with
uniqueness and Lipschitz-stability theorems for recovering a
direction-dependent metric from rich travel-time
data~\cite{deHoop2026,Monkkonen2020}; Section~\ref{sec:inverse} is the
finite-data, nuisance-contaminated, physics-constrained counterpart of
that idealized problem. The organizing question here is how those mathematical data assumptions translate into measurements made by a finite set of moving spacecraft and stations.

This review makes three claims; each is stated with its hypotheses and with the numerical scales at which it can be checked:
\begin{enumerate}
\item \emph{Null data fix only an optical geometry.} Null-signal data determine an optical length functional on spatial paths---of Randers type in a stationary chart---and never the spacetime metric itself: a conformal rescaling changes no light time while shifting every clock rate (Sections~\ref{sec:propertime} and~\ref{sec:static}).
\item \emph{Parity splits the observable content.} In that geometry, on a prescribed route, the direction-even part of the travel time is reciprocal and the direction-odd part is a signed line integral whose closed-route circulation is synchronization-invariant \mbox{(Equations~\eqref{eq:reciprocity} and~\eqref{eq:circulation});} applying the split to free signals requires the endpoint event and clock models in Sections~\ref{sec:timedep} and~\ref{sec:gauge}.
\item \emph{The finite-network inverse problem is linear algebra with nuisances.} To first order in perturbations, travel-time residuals are linear functionals of the unknown structure, so identifiability for a finite link set is governed by the projected sensitivity $(I-NN^{+})H$; angular coverage separates an even quadrupole from $\gamma$ as in Equation~\eqref{eq:angularinfo}, and unconstrained clock offsets can erase that information (Section~\ref{sec:inverse}).
\end{enumerate}

Sections~\ref{sec:foundations} and~\ref{sec:optical} review the classical tests and the relativistic corrections used in navigation. Sections~\ref{sec:gauge} and~\ref{sec:inverse} identify degeneracies in clock and propagation measurements. Section~\ref{sec:prospective} applies those results to proposed measurements of compact masses and mass flows, for which sensitivity to a gravitational signal still requires validation against tracking data.

\subsection{Scope
 and Approach}
This narrative review draws on tracking formulations, experimental tests of propagation and clock rates, optical geometry, and inverse-problem theory. {Three registers are kept distinct: established results are reported with citations to their sources; standard material rederived here for coherence is presented as such where it occurs; and the organizing synthesis---the parity and gauge framing of the inverse problem and the worked degeneracies of Section~\ref{sec:degeneracies}---is the review's own and should be read as proposal rather than consensus.} The illustrative numerical scales use the assumptions given beside each example. {They were cross-checked by independent recomputation: e.g., the grazing Earth--Mars delay
 $9.851\,\upmu\mathrm{s}\times\ln(4r_Ar_B/d^2)=9.851\,\upmu\mathrm{s}\times12.55\simeq124\,\upmu$s, the doubling differential $4(GM_\odot/c^3)\ln2\simeq13.7\,\upmu$s, the Earth-circuit Sagnac difference $4\Omega A/c^{2}\simeq415$~ns, and the peak magnitude of the two-way delay rate, $1.77\times10^{-10}$, derived in Section~\ref{sec:shapiro}.}
 Generative artificial intelligence (AI) assisted with revising the measurement models and bibliography and with deriving, plotting and numerically checking the analytical examples. {The author has checked the AI-assisted derivations, numerical values and references and takes full responsibility for the content (see the Acknowledgments).}

Conventions: metric signature $(-,+,+,+)$; Latin indices are spatial;
$\gamma$ denotes the parametrized post-Newtonian (PPN) spatial-curvature
parameter, equal to $1$ in general relativity (GR); $d$ denotes an impact
parameter (the symbol $b$ is reserved for the Randers one-form $b_i$). We
use the International Astronomical Union (IAU) nominal solar mass parameter
\mbox{$GM_\odot=1.327\,124\,4\times10^{20}\,\mathrm{m^3\,s^{-2}}$
\cite{IAU2015},}
for which
\begin{equation}
\frac{GM_\odot}{c^{3}} = 4.9255\,\upmu\text{s},
\label{eq:solartimeunit}
\end{equation}
the natural unit of solar timing effects.

\subsection{A Short Introduction to Finsler--Randers Geometry}
\label{sec:primer}

The construction can be understood by asking how much length is assigned to a small step. Let \(x(\lambda)\) be a spatial curve and \(y^i=\dd x^i/\dd\lambda\) its tangent. A Riemannian metric assigns
\[
 \dd s=\alpha(x,y)\,\dd\lambda,\qquad
 \alpha(x,y)=\sqrt{a_{ij}(x)y^iy^j},
\]
with \(a_{ij}\) positive definite. At each point, the unit ball \(\alpha\leq1\) is a centered ellipsoid in the tangent space. Its boundary \(\alpha=1\) is the \emph{indicatrix}. Reversing \(y\) leaves the length unchanged.

Finsler geometry allows a more general direction dependence,
\[
 \dd s=F(x,y)\,\dd\lambda,\qquad
 F(x,sy)=sF(x,y)\quad(s>0).
\]
The function is positive and smooth for \(y\ne0\), and
\(g^F_{ij}(x,y)=\tfrac12\partial^2 F^2/\partial y^i\partial y^j\)
is positive definite. Positive homogeneity makes the integrated length independent of the choice of increasing path parameter. The indicatrix is a smooth, strongly convex surface that can have a more general shape than an ellipsoid~\cite{BaoChernShen}. Reversibility, \(F(x,-y)=F(x,y)\), is an additional property that some Finsler metrics possess.

\begin{figure}[htbp]
\centering
\begin{tikzpicture}
\begin{groupplot}[reviewplot,group style={group size=3 by 1,horizontal sep=1.45cm},
  width=.29\linewidth,height=4.7cm]
\nextgroupplot[axis equal image,xmin=-1.65,xmax=1.2,ymin=-1.2,ymax=1.2,
  xtick={-1,0,1},ytick={-1,0,1},xlabel={$y^1$},ylabel={$y^2$},
  title={Riemannian unit ball},ymajorgrids=false]
\addplot[teal!75!black,thick,fill=teal!9,domain=0:360,samples=121,variable=\t]
  ({cos(t)},{sin(t)}) \closedcycle;
\draw[black!40] (axis cs:-1.55,0)--(axis cs:1.15,0);
\addplot[black,only marks,mark=*,mark size=1.2pt] coordinates {(0,0)};
\nextgroupplot[axis equal image,xmin=-1.65,xmax=1.2,ymin=-1.2,ymax=1.2,
  xtick={-1,0,1},ytick={-1,0,1},xlabel={$y^1$},
  title={Randers unit ball},ymajorgrids=false]
\addplot[orange!80!black,thick,fill=orange!10,domain=0:360,samples=121,variable=\t]
  ({cos(t)/(1+.35*cos(t))},{sin(t)/(1+.35*cos(t))}) \closedcycle;
\addplot[black!45,dashed,domain=0:360,samples=121,variable=\t] ({cos(t)},{sin(t)});
\draw[black!40] (axis cs:-1.55,0)--(axis cs:1.15,0);
\draw[->,very thick,orange!80!black] (axis cs:0,0)--(axis cs:-.39886,0)
  node[above,midway,font=\scriptsize] {$W$};
\addplot[black,only marks,mark=*,mark size=1.2pt] coordinates {(0,0)};
\nextgroupplot[xmin=0,xmax=180,ymin=.55,ymax=1.45,
  xtick={0,90,180},ytick={.65,1,1.35},
  xlabel={Angle $\theta$ (deg)},ylabel={$F(\hat y)$},
  title={Cost of a unit step},legend style={at={(.5,.97)},anchor=north,font=\scriptsize}]
\addplot[teal!75!black,thick,dashed,domain=0:180,samples=2] {1} node[pos=.76,above,font=\scriptsize] {$b=0$};
\addplot[orange!80!black,thick,domain=0:180,samples=81] {1+.35*cos(x)} node[pos=.2,right,font=\scriptsize] {$b=0.35$};
\end{groupplot}
\end{tikzpicture}
\caption{From Riemannian length to Randers optical length.
Left: the unit ball for \(\alpha=|y|\) is centered on the tangent-space origin (dot).
Middle: \(F=|y|+0.35\,y^1\) has a shifted, reshaped unit ball. The dashed circle is the original \(\alpha\)-indicatrix. The arrow marks the equivalent Zermelo wind \(W=(-b/(1-b^2),0)\); the \(h\)-unit ellipse translates rigidly by this vector to give the Randers indicatrix.
Right: equal Euclidean steps in opposite directions have optical lengths 1.35 and 0.65.
The constant one-form in this local example has zero closed-path circulation.}
\label{fig:randers-local}
\end{figure}
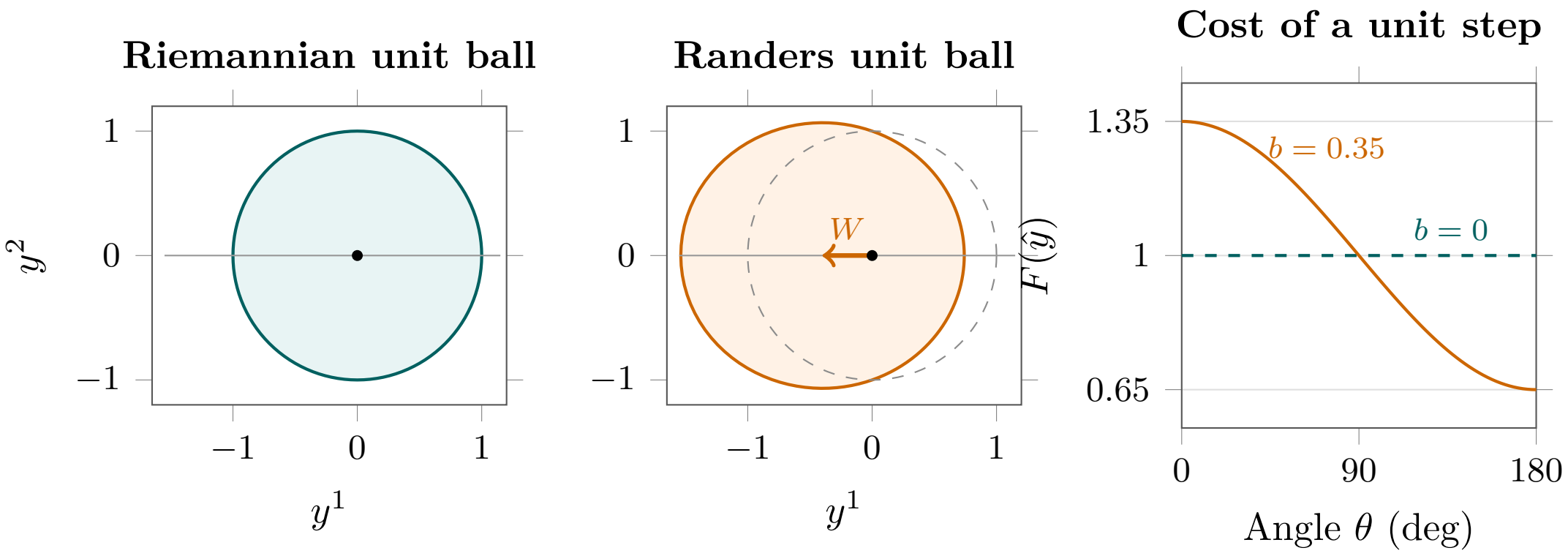

A Randers metric provides a simple example with unequal forward and reverse lengths. It adds a one-form \(\beta\) to the Riemannian term,
\[
 F(x,y)=\alpha(x,y)+\beta(x,y)
 =\sqrt{a_{ij}(x)y^iy^j}+b_i(x)y^i,\qquad
 a^{ij}b_i b_j<1 .
\]
The inequality ensures positivity and strong convexity. The one-form assigns a signed contribution to each step, so
\(F(x,y)-F(x,-y)=2b_i y^i\). In locally orthonormal axes, take
\(\beta=b\,y^1\). A Euclidean unit step at angle \(\theta\) has optical length \(1+b\cos\theta\). For \(b=0.35\), steps along the positive and negative first axis cost 1.35 and 0.65, respectively (Figure~\ref{fig:randers-local}).

The wind picture makes this asymmetry concrete. In Zermelo navigation, an object moves at unit speed relative to a Riemannian medium with metric \(h\), while a wind \(W\) adds to its velocity. With \(W_i=h_{ij}W^j\) and \(q=1-h_{ij}W^iW^j>0\), the travel-time norm is
\[
 F(x,y)=\frac{\sqrt{q\,h_{ij}y^iy^j+(W_i y^i)^2}-W_i y^i}{q},
 \qquad
 a_{ij}=\frac{h_{ij}}q+\frac{W_iW_j}{q^2},\quad b_i=-\frac{W_i}{q}.
\]
Its unit indicatrix obeys \(h_{ij}(y^i-W^i)(y^j-W^j)=1\), a rigid translation of the \(h\)-unit ellipsoid by \(W\)~\cite{GHWW2009}. The two Riemannian tensors \(h_{ij}\) and \(a_{ij}\) are related by the displayed equations. For fixed \(a_{ij}=\delta_{ij}\), the two-dimensional example \(F=|y|+b\,y^1\) has
\[
 (1-b^2)^2\left(y^1+\frac{b}{1-b^2}\right)^2
 +(1-b^2)(y^2)^2=1 .
\]
Thus, both its center and axes change with \(b\). For positive \(b\), its center lies on the negative first axis, consistent with the lower cost of motion in that direction.

In stationary spacetime optics, the coordinate travel time is \(c^{-1}\int F\,\dd\lambda\). Rotation and stationary metric cross terms supply a geometric realization of the wind picture (Section~\ref{sec:randers}). A constant \(b\,\dd x^1=\dd(bx^1)\) can be absorbed into endpoint clock labels. A measurable circulation requires a nonzero closed-path integral, as developed in Section~\ref{sec:gauge}.

\section{Foundations of Relativistic Time Transfer}
\label{sec:foundations}

\subsection{Proper Time, Coordinate Time, and the Measurement Chain}
\label{sec:propertime}

A clock measures the proper time $\tau$ along its own worldline,
$c\,\dd\tau=\sqrt{-g_{\mu\nu}\dd x^{\mu}\dd x^{\nu}}$. A light-time
calculation, by contrast, produces a \emph{coordinate} interval $t_B-t_A$
between emission and reception events in a chosen chart. No experiment
measures the latter directly: every prediction of an actual clock reading
or beat frequency must traverse the chain
\begin{equation}
\text{proper times at endpoints}
\;\longleftrightarrow\;
\text{coordinate times}
\;\longleftrightarrow\;
\text{coordinate light time},
\label{eq:chain}
\end{equation}
with the first link supplied by the endpoint worldlines and the metric at
the endpoints, and the second by the null propagation integral. The
relativistic time scales of the IAU resolutions (Terrestrial Time, TT; Geocentric Coordinate Time, TCG; Barycentric Dynamical Time, TDB; Barycentric Coordinate Time, TCB) are
precisely bookkeeping for the first link at solar-system
accuracy~\cite{Soffel2003,PetitLuzum2010}.
{Conflating the two links is a recurrent source of error in
informal treatments}; several apparent ``paradoxes'' of
Section~\ref{sec:halves} dissolve once the chain is kept explicit.

Two consequences deserve emphasis at the outset. First, a one-way light
time is not observable without a synchronization convention relating the
two endpoint clocks; only round trips timed by a single clock, and certain
closed or differenced combinations, are convention-free
(Section~\ref{sec:gauge}); for a review of the conventionality of distant simultaneity and its gauge interpretation, see Ref.~\cite{AVS1998}.
Second, multiplying the full spacetime metric by a
positive conformal factor changes no null cone and hence no coordinate
light-time functional: null data alone determine the metric at most up to
conformal rescaling, and the missing information must come from proper-time
measurements or from matter dynamics. Light probes a \emph{ratio} of
temporal and spatial metric coefficients. {Consider the constant rescaling $g'_{\mu\nu}=(1+\epsilon)g_{\mu\nu}$ with $\epsilon=10^{-10}$. Along a fixed worldline, $\mathrm{d}\tau'=\sqrt{1+\epsilon}\,\mathrm{d}\tau$. A clock that accumulated one day between two specified events would accumulate an additional $4.32\,\upmu$s in the rescaled metric, about $11\%$ of the daily GPS offset quoted in Section~\ref{sec:rates}. The example compares two normalizations of one metric: a constant factor cancels from the ratio of two clocks' rates. If the factor varies between the clock locations, their rate ratio acquires the factor $\sqrt{(1+\epsilon_A)/(1+\epsilon_B)}$ at the comparison events, while the coordinate light time remains invariant.}

\subsection{Clock Rates: The Gravitational and Kinematic Hierarchy}
\label{sec:rates}

For a clock moving with coordinate velocity $v$ at potential $\Phi$ (with
$\Phi<0$ in a well), the weak-field rate is
\begin{equation}
\frac{\dd\tau}{\dd t}
\simeq 1+\frac{\Phi}{c^{2}}-\frac{v^{2}}{2c^{2}} .
\label{eq:clockrate}
\end{equation}
For a GPS satellite at \(r=26{,}562\) km, gravity contributes \(+45.7\,\upmu\mathrm{s/day}\) and motion contributes \(-7.2\,\upmu\mathrm{s/day}\) relative to a geoid clock. The nominal satellite frequency offset compensates for the net \(+38.5\,\upmu\mathrm{s/day}\)~\cite{Ashby2003}.

Direct tests of the gravitational rate include the Gravity Probe~A rocket
redshift experiment~\cite{Vessot1980}
and the eccentric-orbit Galileo satellite analyses, which reached
fractional accuracy of order $10^{-5}$ on the redshift
coefficient~\cite{Delva2018,Herrmann2018}.
The systematic relativistic theory of time and frequency transfer at
solar-system accuracy has been developed to orders $c^{-3}$ and
$c^{-4}$~\cite{Blanchet2001,Linet2002}, with a metrological review in Ref.~\cite{PetitWolf2005} and the Atomic Clock Ensemble in Space (ACES) measurement concept described in Ref.~\cite{Cacciapuoti2009}. ACES reached the International Space Station in 2025~\cite{ESAACES}. The Deep Space Atomic Clock flight demonstration measured onboard frequency stability, an input to the one-way navigation error budget~\cite{DSAC}.

Optical-clock measurements~\cite{Ludlow2015} resolve the gravitational rate gradient across a millimeter-scale atomic sample~\cite{Bothwell2022}. Equation~\eqref{eq:clockrate} describes such local rates. Propagation also depends on the spatial metric.

\subsection{Clock Rates and Light Propagation in a Static Weak Field}
\label{sec:halves}

Write the static weak-field PPN line element in isotropic coordinates,
\begin{equation}
\dd s^{2}
=-\Big(1+\frac{2\Phi}{c^{2}}\Big)c^{2}\dd t^{2}
+\Big(1-\frac{2\gamma\Phi}{c^{2}}\Big)\delta_{ij}\,\dd x^{i}\dd x^{j},
\qquad \Phi=-\frac{GM}{r}.
\label{eq:ppn}
\end{equation}
In these coordinates, a clock at rest has rate \(1+\Phi/c^2\), independent of \(\gamma\). A photon also samples \(g_{ij}\). The null condition $\dd s^{2}=0$ gives, to first order,
\begin{equation}
c\,\dd t
\simeq\Big[1-\frac{(1+\gamma)\Phi}{c^{2}}\Big]\dd\ell ,
\label{eq:index}
\end{equation}
so that the effective refractive index is \(n=1-(1+\gamma)\Phi/c^2\). The unit coefficient comes from \(g_{00}\) and \(\gamma\) from \(g_{ij}\). The clock-rate argument underlying Einstein's 1911 deflection calculation retains only the first contribution and gives half the GR deflection. The same omission would halve the GR propagation delay. Cassini's conjunction Doppler measurement gave \(1+\gamma=2.000\,021\pm0.000\,023\)~\cite{Bertotti2003}. A navigation model therefore needs independent checks of its clock-rate and light-time predictions (Section~\ref{sec:validation}).

\subsection{The Shapiro Propagation Delay}
\label{sec:shapiro}

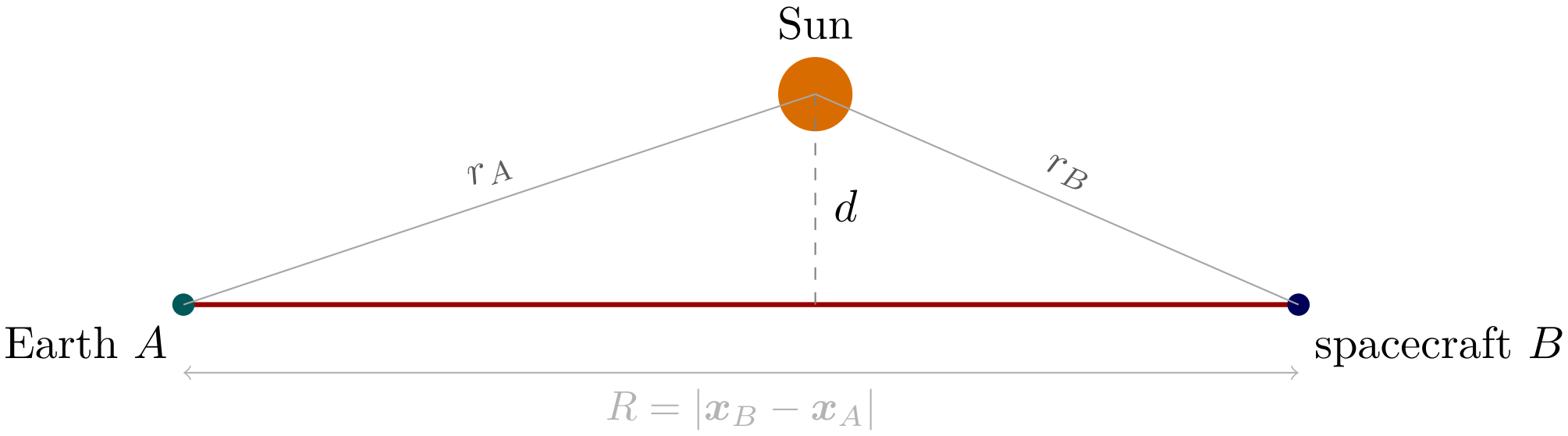
\begin{figure}[htbp]
\centering
\begin{tikzpicture}[scale=1.05]

  \draw[very thick, red!60!black] (0,0) -- (9,0);

  \fill[teal!70!black] (0,0) circle (0.09);
  \fill[blue!35!black] (9,0) circle (0.09);
  \node[below left] at (0,-0.05) {Earth $A$};
  \node[below right] at (9,-0.05) {spacecraft $B$};

  \fill[orange!85!black] (5.1,1.7) circle (0.30);
  \node[above] at (5.1,2.02) {Sun};

  \draw[dashed, gray] (5.1,0) -- (5.1,1.7);
  \node[right] at (5.12,0.8) {$d$};

  \draw[gray!70] (0,0) -- (5.1,1.7) node[midway, above, sloped, gray!70!black] {\small $r_A$};
  \draw[gray!70] (9,0) -- (5.1,1.7) node[midway, above, sloped, gray!70!black] {\small $r_B$};

  \draw[<->, gray!60] (0,-0.55) -- (9,-0.55) node[midway, below] {\small $R=|\bx_B-\bx_A|$};
\end{tikzpicture}
\caption{Superior-conjunction geometry of the first-order calculation. The
straight segment joins the endpoint positions at their respective signal
events; at fixed endpoint radii $r_A$, $r_B$, varying the solar impact
parameter $d$ changes the integrated delay of Equation~\eqref{eq:logformula}, as quantified by Equation~\eqref{eq:doubling}.
Distances are schematic.}
\label{fig:conjunction}
\end{figure}

At first order, Equation~\eqref{eq:index} may be evaluated along the unperturbed straight segment from $\bx_A$ to $\bx_B$ (Figure~\ref{fig:conjunction}), because the Euclidean length is stationary under displacements of the path at fixed endpoints. With $r_{A,B}=|\bx_{A,B}|$ and $R=|\bx_B-\bx_A|$, the excess over $R/c$ is
\begin{equation}
\Delta T_{\rm Sh}
=\frac{(1+\gamma)GM}{c^{3}}\int_\Gamma\frac{\dd\ell}{r}
=\frac{(1+\gamma)GM}{c^{3}}
\ln\!\left(\frac{r_A+r_B+R}{r_A+r_B-R}\right),
\label{eq:logformula}
\end{equation}
the propagation delay of Shapiro's ``fourth test''~\cite{Shapiro1964}. A transparent route to the
logarithm puts the ray along $z$ at impact parameter $d$: the primitive of
$(d^{2}+z^{2})^{-1/2}$ is $\sinh^{-1}(z/d)$, and evaluation at endpoints on
opposite sides of closest approach reproduces
Equation~\eqref{eq:logformula}. For $d\ll r_A,r_B$, the logarithm approaches
$\ln(4r_Ar_B/d^{2})$, which exposes the delay's geometric leverage: at
fixed endpoint radii, \emph{doubling} the impact parameter changes the
one-way delay by
\begin{equation}
\Delta T_{\rm Sh}(2d)-\Delta T_{\rm Sh}(d)
\simeq -\frac{4GM_\odot}{c^{3}}\ln 2
\simeq -13.7\,\upmu\text{s}
\qquad(\gamma=1),
\label{eq:doubling}
\end{equation}
a \emph{differential} prediction immune to any constant link bias. For an Earth--Mars ray with endpoint radii 1 and 1.52 astronomical units (au) grazing the nominal solar limb, the one-way delay is
$\simeq124\,\upmu$s and the round trip $\simeq247\,\upmu$s,
the scale confirmed by the classical radar
\mbox{experiments~\cite{Shapiro1968,Shapiro1971,Anderson1975,Reasenberg1979}}
and by the Cassini measurement of the frequency shift associated with the changing delay~\cite{Bertotti2003,BertottiGiampieri1992}. The use of radar to test the Doppler relation has a separate experimental history~\cite{Shapiro1966}.

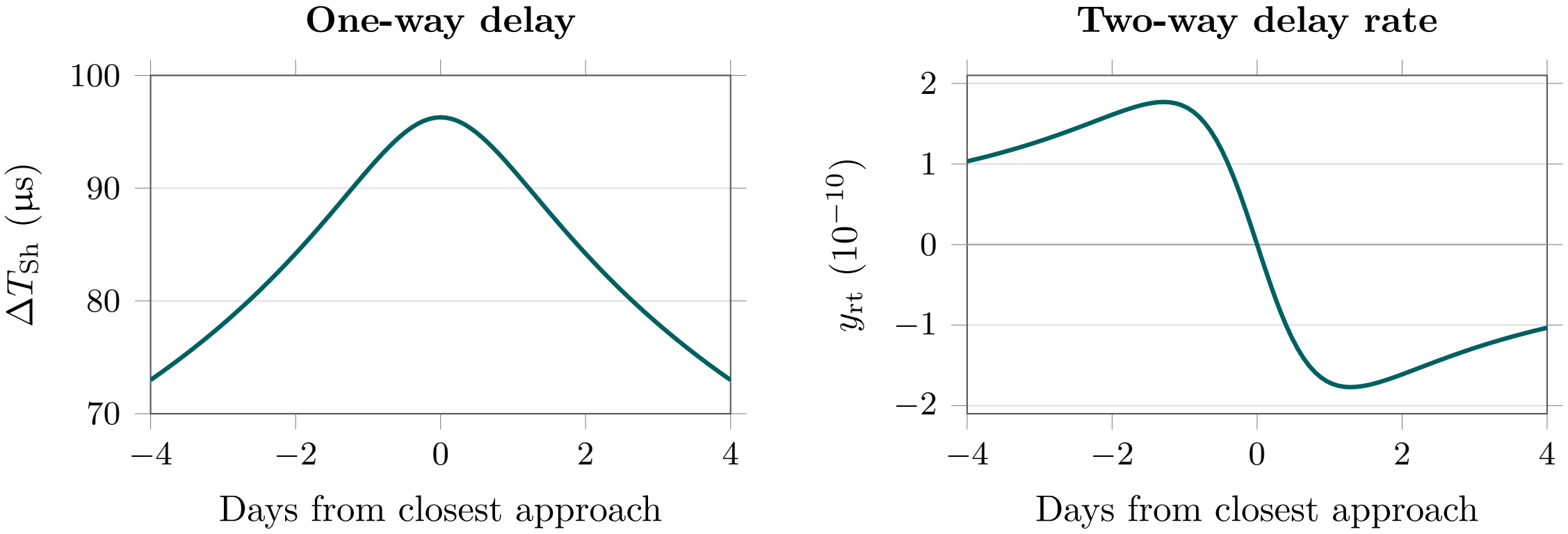
\begin{figure}[htbp]
\centering
\begin{tikzpicture}
\begin{groupplot}[reviewplot,group style={group size=2 by 1,horizontal sep=2.25cm},
  width=.43\linewidth,height=4.8cm,xmin=-4,xmax=4,xtick={-4,-2,0,2,4},
  xlabel={Days from closest approach}]
\nextgroupplot[title={One-way delay},ylabel={$\Delta T_{\rm Sh}$ ($\upmu$s)},
 ymin=70,ymax=100,ytick={70,80,90,100}]
\addplot[revsolid,domain=-4:4,samples=101] {9.85098189528*(9.77399113014-ln(1+(x/1.2883333333)^2))};
\nextgroupplot[title={Two-way delay rate},ylabel={$y_{\rm rt}$ ($10^{-10}$)},
  ymin=-2.1,ymax=2.1,ytick={-2,-1,0,1,2}]
\addplot[gray!70,thin,domain=-4:4,samples=2] {0};
\addplot[revsolid,domain=-4:4,samples=101] {-3.539953247*(x/1.2883333333)/(1+(x/1.2883333333)^2)};
\end{groupplot}
\end{tikzpicture}
\caption{Analytical Earth--Mars conjunction example at \(\gamma=1\).
The fixed endpoint radii are 1 and 1.52 astronomical units (au), the minimum solar distance of
the ray is four solar radii, \(4R_\odot\), and the assumed transverse sweep is 25~km/s.
The right panel plots the derivative of the reciprocal round-trip delay
in the short-count, frozen-geometry limit, positive for an increasing
light time. A received-frequency convention gives the opposite sign.
Both curves are calculated templates.}
\label{fig:shapiro-signal}
\end{figure}

To see what a receiver tracks over a conjunction, put
\(d(t)^2=d_0^2+v_\perp^2t^2\), \(\tau=d_0/v_\perp\) and \(\mu=GM_\odot/c^3\). The near-conjunction logarithm at \(\gamma=1\) gives
\[
 \Delta T_{\rm Sh}(t)=2\mu\ln\!\frac{4r_A r_B}{d_0^2(1+t^2/\tau^2)},
 \qquad y_{\rm rt}(t)=2\frac{\dd\Delta T_{\rm Sh}}{\dd t}
             =-\frac{8\mu t}{\tau^2+t^2}.
\]
The factor of two in \(y_{\rm rt}\) assumes the same geometry for both legs. For actual Doppler counts, difference the modeled two-leg light time between the two count boundaries and divide by the count duration. In Figure~\ref{fig:shapiro-signal}, the one-way delay peaks at \(96.3\,\upmu{\rm s}\), equivalent to \(28.9\)~km of one-way range. This is a modeled correction. A residual 1 ns error in a one-way time corresponds to 0.300 m along the line of sight; mapping a two-way time error to conventional range instead gives \(c\,\delta T_{\rm rt}/2\). Cross-track position requires additional viewing geometry. The delay rate vanishes at closest approach and has extrema of magnitude \(1.77\times10^{-10}\) at \(t=\pm1.29\) days. Its sign change reflects temporal differentiation; the monopole delay itself is reciprocal under path reversal. Resolving the extrema requires Doppler count intervals short compared with $\tau$; the condition is mild---a count duration of $0.25\,\tau$ ($\simeq$7.7~h here) smooths the extremum by only $0.3\%$. The sterner requirement falls on detrending: for dense, uniformly spaced observations with equal weights over the plotted $\pm4$-day window, subtracting the least-squares quadratic in time absorbs all but $6.8\,\upmu$s peak-to-peak of this one-way template, so the usable signal is the non-polynomial residual of the conjunction-timescale variation, not the full $96.3\,\upmu$s peak.

Equation~\eqref{eq:logformula} gives
\emph{coordinate} time in the stated chart; converting to a clock
observable requires the endpoint link of Equation~\eqref{eq:chain}. In
a fit, the large quasi-constant part of the logarithm is absorbed by clock
and orbit parameters; what carries the test is the conjunction-timescale
\emph{variation} of $\ln(4r_Ar_B/d(t)^{2})$, a point that recurs with
force in Section~\ref{sec:prospective}. In strong-lens time-delay cosmography, image arrival-time differences contain both a geometric path-length term and a gravitational potential term, together with cosmological distance factors~\cite{Refsdal1964,TreuMarshall2016}. The comparison with solar-system timing concerns the potential contribution and the use of differential arrival times.

For the broader
experimental status of the post-Newtonian parameters, see
Ref.~\cite{Will2006}.

\subsection{Endpoint Motion, Sagnac Terms, and Observable Types}
\label{sec:endpoints}

Real links join moving endpoints, and the dominant time dependence of any
tracking observable is kinematic, not gravitational: the R\o mer term
$R(t)/c$ varies by hundreds of seconds over a synodic period, and
aberration and special-relativistic Doppler terms follow at successive
orders in $v/c$. These are not noise; they are signal for the orbit
determination and are modeled to precision far exceeding the relativistic
delays~\cite{Moyer2003}. The operationally important classification is by
\emph{observable type}~\cite{ThorntonBorder2000}: a coherent two-way range
or Doppler pass is timed by a single station clock and is insensitive to
the distant clock and to synchronization convention; a one-way time tag
compares two clocks and is sensitive to both; interferometric observables
(VLBI, same-beam differencing) measure arrival-time \emph{differences}
across anchored baselines. Which relativistic terms are observable depends
on the type, a theme formalized in Section~\ref{sec:gauge}.

Rotation supplies the textbook case. On a rotating platform, closed
signal routes traversed in opposite senses return with a time difference
$4\bm\Omega\cdot\bm A/c^2$ to leading order, where \(\bm A\) is the oriented enclosed area~\cite{Post1967}. For a circular equatorial path fixed to Earth's surface, this is approximately \(415\)~ns between opposite complete circuits. The \(207\)~ns value is the magnitude of the shift on one circuit relative to the nonrotating light time. Individual global navigation satellite system (GNSS) links use the projected areas of their actual paths~\cite{Ashby2003}.

The Sagnac term is the prototype of a
direction-odd, circulation-type observable: it will reappear as the
rotational member of the general odd sector in
Section~\ref{sec:randers}, and it is also the reason any claimed
gravitational circulation signal must first be cleaned of platform
rotation (Section~\ref{sec:loops}).

\subsection{Moving Gravitating Bodies and the Velocity Correction}
\label{sec:moving}

Consider a uniformly moving monopole in the near zone. We linearize its field in \(GM\) and retain terms through first order in \(v/c\). At this order, the boosted static field can be expressed using the source's instantaneous position at each event along the ray. Integrating the scalar and mass-current terms along the ray gives a longitudinal correction involving \(v_\parallel=\bv\cdot\bn\),
\begin{equation}
\Delta T
=\frac{2GM}{c^{3}}
\Big(1-\frac{\bv\!\cdot\!\bn}{c}\Big)\,
\Lambda_{\rm rel}
+\mathcal O\!\left(\frac{GM}{c^3}\frac{v^{2}}{c^{2}}\right),
\qquad
\Lambda_{\rm rel}=\ln\!\left(\frac{r_A+r_B+R_{\rm rel}}{r_A+r_B-R_{\rm rel}}\right),
\label{eq:kopeikin}
\end{equation}
where $\bm r_i=\bx_i-\bm z(t_i)$ and $r_i=|\bm r_i|$ use the source position $\bm z$ at emission ($i=A$) and reception ($i=B$), and $R_{\rm rel}=|\bm r_B-\bm r_A|$. Along the reference ray, $\ell$ measures distance from the emitter, $\bn$ points toward the receiver, and $\bm r(\ell)=\bm r_A+(\bn-\bv/c)\ell$ because the source advances during flight. The effective impact parameter is $d_{\rm eff}=\min_{0\leq\ell\leq R}|\bm r(\ell)|$, with $R=|\bx_B-\bx_A|$. This instantaneous-position representation agrees with the retarded-field result to the retained order for uniform motion~\cite{Kopeikin2001,SoffelHan2015}.

To see the origin of the prefactor, write $q=|\bn-\bv/c|$ and $\beta_\parallel=\bv\cdot\bn/c$. Changing from $\ell$ to distance along the relative segment gives $\int_0^R \mathrm{d}\ell/|\bm r(\ell)|=\Lambda_{\rm rel}/q$. The scalar and mass-current terms in GR give the integrand the weight $1-2\beta_\parallel$ in units of $2GM/c^3$. Since $q=1-\beta_\parallel+O(v^2/c^2)$, their integrated coefficient is $(1-2\beta_\parallel)/q=1-\beta_\parallel+O(v^2/c^2)$. Positive $\beta_\parallel$ reduces the delay at fixed $\Lambda_{\rm rel}$. The 2002 Jupiter--quasar experiment measured the tangential deflection at \(0.98\pm0.19\) times its predicted value~\cite{FomalontKopeikin2003}. That angular measurement involved Jupiter's transverse motion and aberration~\cite{Will2003,Klioner2003}. The explicit longitudinal term in Equation~\eqref{eq:kopeikin} changes sign under reversal at fixed effective geometry. For scale, $GM_{\rm J}/c^{3}=4.70$~ns; a ray grazing Jupiter (impact parameter one Jovian radius) between endpoints at 1 and 10~au has monopole delay $2(GM_{\rm J}/c^{3})\Lambda_{\rm rel}\simeq0.18\,\upmu$s, and with $v_{\rm J}/c\simeq4.4\times10^{-5}$, the longitudinal term is of order $10$~ps---at current precision, this is a formal bookkeeping term rather than a measurable timing signal; the 2002 measurement quoted above tested the \emph{deflection}, not this term. An actual return link samples different events and requires a separate calculation for each leg, including when testing cancellations of Lorentz-violating coefficients~\cite{Bailey2009}.

Source acceleration or higher-order velocity terms require a retarded-field treatment consistent with the chosen expansion~\cite{KopeikinSchafer1999}. Solar barycentric motion also enters precision models of conjunction delay and Doppler~\cite{Kopeikin2007,Bertotti2008}. For a uniformly moving body, the field is static in its rest frame. Changing frames redistributes terms between endpoint motion and propagation while preserving the predicted proper-time tags.

\section{Optical Geometry of Time Transfer}
\label{sec:optical}

\subsection{Static Fields: Riemannian Optical Metric}
\label{sec:static}

For a static metric $\dd s^{2}=-V(\bx)^{2}c^{2}\dd t^{2}
+h_{ij}\dd x^{i}\dd x^{j}$, the null condition yields
$c\,\dd t=\sqrt{a_{ij}\dd x^{i}\dd x^{j}}$ with the \emph{optical metric}
$a_{ij}=h_{ij}/V^{2}$. Fermat's principle holds in its classical form: the
spatial ray makes the arrival-time functional stationary at fixed
endpoints~\cite{Perlick2000}. The weak-field case \eqref{eq:index} is the
conformally flat instance $a_{ij}=n^{2}\delta_{ij}$. The conformal
ambiguity of Section~\ref{sec:propertime} is manifest here: $a_{ij}$ is
invariant under $g_{\mu\nu}\to\omega^{2}g_{\mu\nu}$, so null data
determine the optical metric, never the spacetime metric outright.

\subsection{Stationary Fields: Randers Geometry and the Parity Split}
\label{sec:randers}

In a stationary chart with a timelike time-translation vector, spacelike time slices, and nonzero shift $g_{0i}$, light propagation acquires a directional term. Solving the
null quadratic for the future root gives
$c\,\dd t=F(\bx,\dd\bx)$ with
\begin{equation}
F(\bx,\bm y)=\sqrt{a_{ij}y^{i}y^{j}}+b_{i}y^{i},
\qquad
a_{ij}=\frac{g_{0i}g_{0j}-g_{00}g_{ij}}{g_{00}^{2}},
\qquad
b_{i}=-\frac{g_{0i}}{g_{00}} ,
\label{eq:randers}
\end{equation}
a Randers--Finsler norm (for $a$ positive definite and
$a^{ij}b_ib_j<1$)~\cite{GHWW2009,Randers1941,BaoChernShen}. The
arrival-time functional $T[\Gamma]=c^{-1}\!\int_\Gamma F\,\dd\lambda$ is
stationary on the physical ray; stationarity, not a global infimum,
selects the ray on a given branch, the infimum picking out only the
earliest image when several exist.

A central structural feature is parity. The length term is even under
$\bm y\to-\bm y$; the one-form term is odd. Traversing a prescribed
spatial route in reverse therefore preserves the length integral and flips
the one-form integral, giving the exact reciprocity relation
\begin{equation}
T[\Gamma]-T[\bar\Gamma]=\frac{2}{c}\int_{\Gamma} b_i\,\dd x^{i} .
\label{eq:reciprocity}
\end{equation}
Here, \(\Gamma\) runs from \(A\) to \(B\), and \(\bar\Gamma\) traverses that same prescribed spatial path in reverse. Equation~\eqref{eq:reciprocity} therefore presumes a stationary chart and a \emph{prescribed} route; it is an identity of the functional, not of free signals. Free rays between the same endpoints can follow different stationary paths in a Randers geometry. Their travel times must then be evaluated on their respective paths. In multiple-image situations, the forward and reverse signals must be matched image by image before the split of Equation~\eqref{eq:evenodd} is formed. For a forward and reverse pair, define the full coordinate-time combinations
\begin{equation}
T_{\rm even}=\tfrac12\big(T_{A\to B}+T_{B\to A}\big),
\qquad
T_{\rm odd}=\tfrac12\big(T_{A\to B}-T_{B\to A}\big).
\label{eq:evenodd}
\end{equation}
On the prescribed path, \(T_{\rm even}\) contains the entire reciprocal optical length, including the monopole delay. \(T_{\rm odd}\) contains the stationary one-form, which includes rotation and gravitomagnetic contributions. Time-dependent velocity terms require the event model below. Evidence for frame dragging also comes from satellite orbital precession and Gravity Probe B gyroscope precession~\cite{Ciufolini2004,Everitt2011}.

The Randers construction also runs in reverse:
Zermelo navigation generates stationary optical geometries from wind
data~\cite{Zermelo2024}. For a weak odd perturbation of a
reversible background, first-order perturbation theory evaluates both
directions on the same background ray (the background functional being
stationary), so Equation~\eqref{eq:reciprocity} survives endpoint-fixed
perturbative treatment; moving endpoints and asynchronous exchanges
require an explicit event model before the symmetry argument applies
(Section~\ref{sec:timedep}).

On an exactly retraced path in a stationary field, the outgoing and incoming one-form integrals cancel. For coherent two-way tracking with emission at \(A_0\), turnaround at \(B\), and reception at \(A_1\), the first-order term is \(c^{-1}(\int_{A_0B}b+\int_{BA_1}b)\) on the two reference rays. The station proper-time model completes the prediction. Translating a published two-way constraint into a bound on a one-form requires these event and path geometries.

\subsection{Parametrized Extensions and Existing Constraints}
\label{sec:extensions}

The Randers function \eqref{eq:randers} descends from a metric theory. It
is natural to ask what timing data say about propagation that does
\emph{not}. Consider the general weak-field ansatz
\begin{equation}
F(\bx,\bm y)=
\Big[1-\frac{(1+\gamma)\Phi}{c^{2}}\Big]|y|
+\frac{\mathcal A_i(\bx)\,y^{i}}{c^{2}}
+\epsilon\,\frac{\Phi(\bx)}{c^{2}}\,
Q(\hat{\bm y})\,|y| ,
\label{eq:ansatz}
\end{equation}
where $Q$ is a direction-even anisotropy of zero angular average (e.g., the
quadrupole $Q=(\hat{\bm y}\!\cdot\!\bn_0)^{2}-\tfrac13$ about a fixed axis
$\bn_0$). The three terms in Equation~\eqref{eq:ansatz} represent the leading possibilities: an isotropic scalar term, an odd one-form, and an even anisotropy. By first-order perturbation theory about the stationary
background ray, each term contributes its line integral along the
unperturbed path, so timing residuals are \emph{linear} functionals of the
unknown structure---the fact that makes the inverse problem of
Section~\ref{sec:inverse} tractable.

Constraints on the even anisotropic sector exist. L\"ammerzahl, Perlick, and Hasse~\cite{LPH2012} derive bounds on specific perturbation functions in a static, spherically symmetric Finsler model using several solar-system observables. Assigning these bounds to the parameters of Equation~\eqref{eq:ansatz} would require an explicit mapping of the models.

Within the gravitational
Standard-Model Extension (SME), the anisotropic $\bar s^{JK}$ coefficients
imprint conjunction-timescale signatures qualitatively different from the
GR logarithm, with Cassini-class sensitivity estimated at the
$10^{-4}$--$10^{-5}$ level and dedicated missions projected
further~\cite{Bailey2009,BaileyKostelecky2006,KosteleckyTasson2011}.

Complementary SME bounds come from lunar laser ranging~\cite{Battat2007}
and atom-inter\-fer\-o\-met\-ric gravimetry~\cite{Muller2008,Chung2009}, with
coefficient compilations maintained in Ref.~\cite{KosteleckyRussell}. On
the theory side, Finsler extensions of spacetime geometry are reviewed in
Refs.~\cite{Pfeifer2019,KosteleckyPLB2011}, and field-theoretic
Finsler--Randers gravity models with solar-system applications have been
developed in Refs.~\cite{Triantafyllopoulos2020,Kapsabelis2021}.
One-way tags with independently constrained clocks, differential interferometric delays and closed signal routes have different sensitivities to the odd sector. Sections~\ref{sec:gauge} and~\ref{sec:inverse} give the corresponding gauge and sampling conditions.

\subsection{Where the Stationary Description Ends}
\label{sec:timedep}

The stationary Randers functional gives the exact coordinate travel time along a prescribed spatial path. When the field evolves during flight, the first-order delay instead samples the spacetime perturbation at successive events along a reference null ray.

\emph{(i) The
 forward model survives as a null-ray transform.} For
$g_{\mu\nu}=\eta_{\mu\nu}+h_{\mu\nu}$ evaluated along the unperturbed ray
$x(\ell)=x_A+\bn\ell$, $t(\ell)=t_A+\ell/c$,
\begin{equation}
\delta T_{AB}(t_A)=\frac{1}{2c}\int_{0}^{R}
\Big[h_{00}+2h_{0i}n^{i}+h_{ij}n^{i}n^{j}\Big]_{(t_A+\ell/c,\;x_A+\bn\ell)}
\dd\ell ,
\label{eq:nullray}
\end{equation}
with each metric component evaluated when the signal passes. The instantaneous potentials of Section~\ref{sec:moving} apply within the stated near-zone, uniform-motion approximation. Moving endpoints fix the boundary events of the integral.

The time dependence also changes how the coordinate freedom appears. Set \(x^0=ct\) and \(k^\mu=(1,\bn)\) on the straight reference ray. A perturbation \(h_{\mu\nu}=\partial_\mu\xi_\nu+\partial_\nu\xi_\mu+\varphi\eta_{\mu\nu}\) contributes
\begin{equation}
 \delta T_{AB}=\frac{1}{c}\,[\xi_\mu k^\mu]_A^B .
 \label{eq:endpointgauge}
\end{equation}
Indeed, \(k^\mu\partial_\mu=\dd/\dd\ell\) along the ray and \(\eta_{\mu\nu}k^\mu k^\nu=0\). The conformal term drops out and the coordinate term reduces to endpoint values. It vanishes for a gauge field fixed to zero at the endpoints. Otherwise, the endpoint coordinate changes must be included when predicting physical time tags. These are established ambiguities of the tensor light-ray transform; rigorous kernel characterizations require geometric and data assumptions~\cite{Feizmohammadi2021}. Additional blind directions of a finite spacecraft network depend on its sampled rays.

\emph{(ii) The parity split requires an event model.} Suppose the forward and reverse effective sampling epochs are \(t_f\) and \(t_r\), with \(\Delta t=t_r-t_f>0\). Half the forward-minus-reverse difference of a slowly varying reciprocal delay contains \(-\Delta t\,\dot T_{\rm even}/2\) to first order about their midpoint. In a transit with transverse scale \(d_\perp\) and speed \(v_\perp\), its magnitude scales with \(\Delta t\,v_\perp/d_\perp\) times the varying delay scale. Comparison with a velocity term additionally depends on the line-of-sight speed, the fitted waveform and the scheduling. Simultaneous independent emissions and sequential relays sample different event sets. A single return clock removes interclock synchronization errors, but even counter-circulating signals sample a changing field at different times on each leg. The residual from this effect and the uncertainty of its subtraction belong in the fit.

\emph{(iii) Effective geometry remains a useful summary.} At any instant,
the weak time-dependent field defines
$F(t,\bx,\bm y)=|y|+\tfrac{1+\gamma}{c^{2}}U(\bx,t)|y|
-\tfrac{4}{c^{3}}\bm V(\bx,t)\!\cdot\!\bm y+\cdots$, where $U,\bm V$ are the
Newtonian potentials of the mass density and mass current; the network
then reconstructs an effective travel-time \emph{geometry}, not merely a
scalar potential. This is the sense in which the Finsler language remains
load-bearing off the stationary case, while its global theorems
(reciprocity as an exact identity, Fermat stationarity of a
time-independent functional) must be re-derived event by event.

\section{Synchronization Gauge Freedom and Invariant Content}
\label{sec:gauge}

\subsection{What an Open Link Cannot Determine}
\label{sec:openlink}

Consider a network of stations whose readings have been converted to a
common coordinate rate, with residual additive offsets $o_i$ (seconds).
The constant-offset model presumes stations at rest in the stationary chart over an analysis span short enough that clock drift is negligible or separately calibrated; a drifting clock contributes additional nuisance columns (rate, aging) in the fit of Section~\ref{sec:sensitivity}, and a moving station replaces $o_i$ by a time-dependent endpoint term that must be carried in the event model.
A one-way time tag on link $i\to j$ delivers
\begin{equation}
m_{ij}=T_{ij}+o_j-o_i
\label{eq:tag}
\end{equation}
after calibrated instrumental and media delays are removed. Under the
coordinate change $ct'=ct+\chi(\bx)$---a relabeling of simultaneity, i.e.\,
a resynchronization---the optical one-form and the offsets transform as
\begin{equation}
b\;\to\;b+\dd\chi ,
\qquad
T'_{ij}=T_{ij}+\frac{\chi_j-\chi_i}{c},
\qquad
o'_i=o_i-\frac{\chi_i}{c},
\label{eq:gaugetransf}
\end{equation}
and the \emph{measured} $m_{ij}$ is exactly unchanged. This is not an
approximation or a noise statement: even perfect open-link data cannot
distinguish an exact one-form $\dd\chi$ in the geometry from a relabeling
of the clocks. The one-form of a timing network is an abelian connection
on the space of simultaneity conventions, and the exact forms are its
gauge orbit. (Boundary-rigidity results for Randers metrics make the same
point from the mathematical side: reconstruction theorems recover the
one-form only modulo exact forms, even under much richer boundary
data~\cite{Monkkonen2020}.)
The insistence on convention-free combinations has a distinguished
ancestor in the relativistic-positioning literature, where GPS-type
observables are constructed from signal exchanges without any background
chart at all~\cite{Rovelli2002,Coll2013}.

\subsection{What a Loop Retains}
\label{sec:loops}

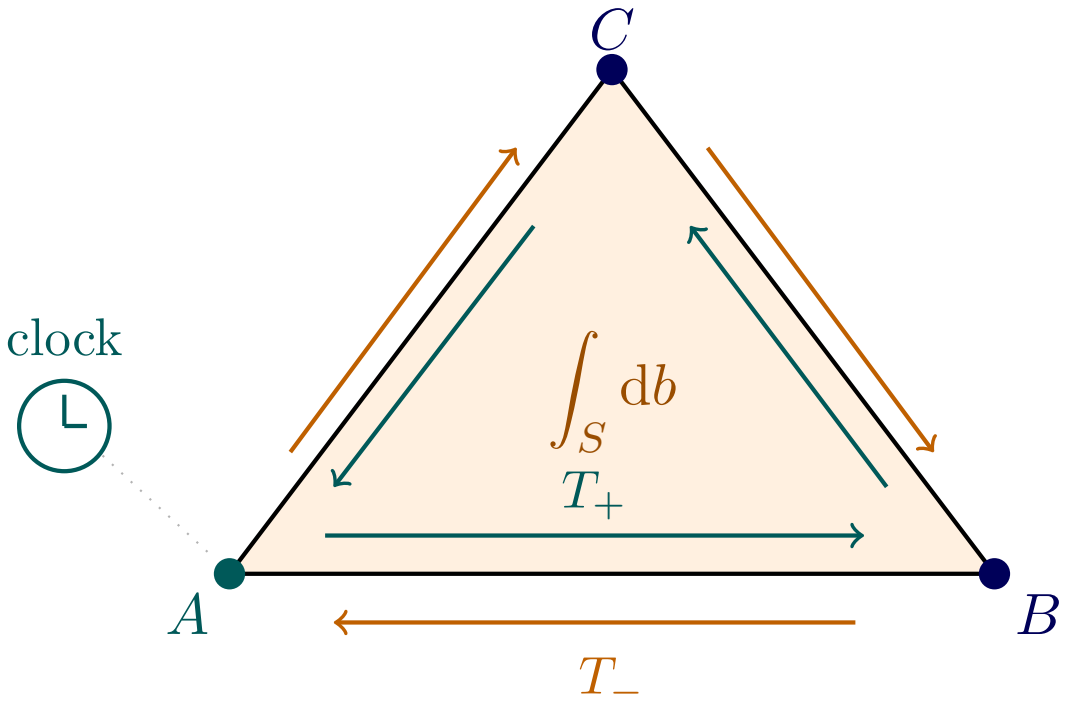
\begin{figure}[htbp]
\centering
\begin{tikzpicture}[scale=1.15]

  \fill[orange!12] (0,0) -- (4.4,0) -- (2.2,2.9) -- cycle;
  \node[orange!60!black] at (2.2,1.05) {$\displaystyle\int_S \dd b$};

  \draw[thick] (0,0) -- (4.4,0) -- (2.2,2.9) -- cycle;

  \fill[teal!70!black] (0,0) circle (0.09) node[below left] {$A$};
  \fill[blue!35!black] (4.4,0) circle (0.09) node[below right] {$B$};
  \fill[blue!35!black] (2.2,2.9) circle (0.09) node[above] {$C$};

  \draw[teal!70!black, thick] (-0.95,0.85) circle (0.26);
  \draw[teal!70!black, thick] (-0.95,0.85) -- (-0.95,1.03);
  \draw[teal!70!black, thick] (-0.95,0.85) -- (-0.82,0.85);
  \node[above, teal!70!black] at (-0.95,1.14) {\small clock};
  \draw[gray!60, dotted] (-0.73,0.68) -- (-0.12,0.12);

  \draw[->, teal!70!black, thick] (0.55,0.22) -- (3.65,0.22);
  \draw[->, teal!70!black, thick] (3.78,0.5) -- (2.65,2.0);
  \draw[->, teal!70!black, thick] (1.75,2.0) -- (0.6,0.5);
  \node[teal!70!black] at (2.1,0.45) {\small $T_{+}$};
  \draw[->, orange!75!black, thick] (3.6,-0.28) -- (0.6,-0.28);
  \draw[->, orange!75!black, thick] (2.75,2.45) -- (4.05,0.7);
  \draw[->, orange!75!black, thick] (0.35,0.7) -- (1.65,2.45);
  \node[orange!75!black] at (2.2,-0.62) {\small $T_{-}$};
\end{tikzpicture}
\caption{Circulation observable on a closed signal route. Two signals
emitted together at $A$ traverse the stationary triangle in opposite
senses and are timed on return by the clock at $A$ alone: the even length
cancels link by link and the synchronization terms sum to zero around each closed circuit, leaving the
gauge-invariant circulation of Equation~\eqref{eq:circulation}, the flux of
$\dd b$ through the spanning surface. Platform rotation produces a
circulation of its own (Section~\ref{sec:endpoints}) and must be modeled
independently.}
\label{fig:loop}
\end{figure}

Close the route. Guide two signals around a stationary triangle
$A\to B\to C\to A$ in opposite senses, emitted together at $A$ and timed
on return by the clock at $A$ alone (Figure~\ref{fig:loop}). The even length cancels link by link,
every $\chi$-term cancels around the circuit, and the arrival difference
is the \emph{circulation}
\begin{equation}
T_{+}-T_{-}=\frac{2}{c}\oint b=\frac{2}{c}\int_{S}\dd b ,
\label{eq:circulation}
\end{equation}
in coordinate time. A stationary clock at \(A\) measures \(\sqrt{-g_{00}(A)}(T_+-T_-)\). The flux equality follows from Stokes' theorem when $b$ is smooth across a spanning surface $S$. The
observable is gauge-invariant, convention-free, and single-clock: this is
the Sagnac architecture, with $\dd b$ playing the role that $2\bm\Omega/c$
plays for platform rotation---which is also the principal systematic, since
rotation of the relay platforms produces circulation of its own and must
be modeled independently before any residual is attributed to gravity.

For scale, a uniform field-strength density $\kappa$ (so
$\dd b=\kappa\,\dd x\wedge\dd y$) threading a right triangle with legs
$L$ gives $T_+-T_-=\kappa L^{2}/c$: for $\kappa=10^{-18}\,\mathrm m^{-1}$,
this is $3.3$~fs at $L=10^{3}$~km and $3.3$~ns at $L=10^{6}$~km.

These numbers illustrate units and the quadratic area scaling only; they
are not solar-system estimates. One triangle measures one flux; adjacent
triangles map its spatial variation.

\subsection{Invariant Content and the Null Space of the Odd Transform}
\label{sec:invariants}

With free endpoint offsets, a change \(b\mapsto b+\dd\chi\) can be absorbed by the clock labels. A purely radial form \(\beta(r)\dd r\) is an example. The degeneracy is not numerically small. For the primer's illustrative $|b|=0.35$, a straight baseline of $R=1.5\times10^{11}$~m carries a forward-minus-reverse asymmetry of $2bR/c\simeq350$~s, absorbed without residue into clock labels on open links, while moving an endpoint by 1~m changes it by only $2b/c\simeq2.3$~ns; no open-link precision distinguishes the two descriptions, and only closed-path integrals survive. For boundary-to-boundary ray data with fixed boundary clocks, the exact-form kernel requires \(\chi\) constant on the boundary. Identifying this as the entire kernel requires adequate ray coverage and solenoidal injectivity on the chosen geometry~\cite{Sharafutdinov1994}; for a survey of tensor tomography, see Ref.~\cite{PSU2014}. A finite network also misses fields supported away from every observed ray. Direction-even tensor recovery has its own coordinate and coverage ambiguities.

For a connected network with \(V\) fixed stations, \(E\) oriented measurements and constant station offsets, let \(D\) be the edge-by-node incidence matrix. The edge residual vector takes the form \(h+Do\), where \(h_e=c^{-1}\int_e b\) after the reciprocal reference time is subtracted. Clock-independent weights obey \(D^Tz=0\). Since \(\mathrm{rank}\,D=V-1\), there are \(E-V+1\) independent cycle combinations. For a four-station network with all six links measured in both directions, the twelve raw measurements contain six odd (direction-antisymmetric) combinations; the $V-1=3$ free offsets absorb three of them, leaving $E-V+1=3$ invariant cycle sums. Against these three invariants stands, for instance, a three-component one-form sampled at the four stations---twelve unknowns---so pointwise reconstruction is underdetermined and requires either a parametrized field model or many more independent loops per node. A triangle supplies one such sum; it has sensitivity to a proposed field only when its projected circulation is nonzero. Moving stations, clock drifts and instrument biases introduce additional columns in the finite-network fit below.

\section{The Inverse Problem for a Finite Network}
\label{sec:inverse}

\subsection{Sensitivity Formulation with Nuisance Projection}
\label{sec:sensitivity}

Let the propagation model be parametrized as
$F=F_0+\sum_k\theta_k\psi_k$ with each $\psi_k$ positively homogeneous of
degree one in the tangent and small enough to preserve positivity and
convexity. Differentiating the stationary travel time of observation $e$
gives the sensitivity matrix
\begin{equation}
H_{ek}=\frac{1}{c}\int_{\Gamma_0^{e}}\psi_k(x,\dot x)\,\dd\lambda ,
\label{eq:Hmatrix}
\end{equation}
evaluated on the reference ray. A realistic residual also responds to
clock parameters, ephemerides, and media; collecting their linearized
effects in a nuisance matrix $N$ with parameters $\eta$, the joint model
for the whitened residual vector is $r=H\theta+N\eta+\text{noise}$.
The noise model is stated once for the whole section: raw residuals are whitened by a known or separately estimated covariance $C$ (multiplication by $C^{-1/2}$), after which the error vector is taken to have zero mean and unit covariance; correlated noise beyond $C$, unmodeled systematics, or a misspecified $C$ are outside the expressions below and must be budgeted separately. A
geometric parameter combination is identifiable only if its signature
survives the nuisance fit, i.e., only through the projected sensitivity
$(I-NN^{+})H$ with $N^{+}$ the Moore--Penrose inverse; small singular
values of the projected matrix are the quantitative statement of
degeneracy. External clock or orbit constraints enter as rows of their
own and must be included explicitly before a sensitivity claim is made.
In an idealized problem, de Hoop and colleagues prove uniqueness and Lipschitz stability for a simple irreversible Finsler geometry from the collection of travel-time functions from every interior source to the full boundary, with stability measured in distances defined for their data and geometries~\cite{deHoop2026}. The gap between that theorem's data
assumptions and a finite link set with nuisance parameters is precisely
what the projected-sensitivity analysis quantifies.

For a specified signal column \(h\) in whitened units, define \(h_\perp=(I-NN^+)h\), including competing physical parameters in \(N\) when they are fitted. With unit-covariance Gaussian errors, the one-parameter standard error is \(1/\|h_\perp\|\). A coefficient of magnitude \(3/\|h_\perp\|\) gives an expected signal-to-noise ratio of three at a fixed template. When \(h_\perp=0\), increasing timing precision cannot recover that coefficient from the specified measurements. A blind search over multiple templates also requires a trials-factor correction.

\subsection{Worked Degeneracies}
\label{sec:degeneracies}

Three instructive examples are provided, in order of increasing subtlety. Each states its observable type and endpoint model, since both decide which columns enter the fit: the exact-form example uses one-way tags with free station offsets (Section~\ref{sec:openlink}); the quadrupole example uses calibrated one-way light-time residuals with fixed stations and the stated per-group offsets; the mimicry example applies to any first-order timing functional.

\subsubsection{Exact One-Form Versus Clock Offsets}
By
Equation~\eqref{eq:gaugetransf}, the column of any exact-form perturbation lies
entirely inside the span of free endpoint offsets: the projected
sensitivity vanishes identically. A simulation that injects $\dd\chi$ and
watches it disappear into fitted offsets is the correct \emph{analytic
check} of a reconstruction pipeline, not a failure of it.

\subsubsection{How
 Much Angular Coverage Separates a Quadrupole from \texorpdfstring{\(\gamma\)}{gamma}?}
Consider calibrated one-way light-time residuals for the monopole and quadrupole in Equation~\eqref{eq:ansatz}. Assume a fixed, known quadrupole axis, straight reference rays, and independent errors of variance \(\sigma_e^2\). Let \(g_e=-c^{-3}\int_e\Phi\,\dd\ell\) be the monopole response in seconds and \(Q_e=(\bn_e\cdot\bn_0)^2-1/3\) the angular factor on ray \(e\). The two derivatives of the residual are \(g_e\) for \(\gamma\) and \(-g_eQ_e\) for the quadrupole amplitude \(\epsilon\). With only these two parameters free, define \(w_e=g_e^2/\sigma_e^2\), \(W=\sum_e w_e>0\) and \(\bar Q_w=\sum_e w_e Q_e/W\). Fitting \(\gamma\) removes the mean angular response. The remaining inverse variance of \(\epsilon\) in linear weighted least squares is
\begin{equation}
 {\cal I}_{\epsilon\mid\gamma}
 =\sum_e w_e Q_e^2-\frac{(\sum_e w_e Q_e)^2}{W}
 =\sum_e w_e(Q_e-\bar Q_w)^2 .
 \label{eq:angularinfo}
\end{equation}
This follows by subtracting the projection onto the whitened monopole column. It assigns information to angular differences according to both the precision and the gravitational response of each link. Reversing a ray leaves \(Q_e\) unchanged, so observing both directions on the same line adds no angular diversity.

For two groups at fixed orientations, let \(f\) and \(1-f\) be their fractions of \(W\). Then, \({\cal I}_{\epsilon\mid\gamma}=Wf(1-f)(Q_1-Q_2)^2\). At fixed total weight, the largest information is \(W/4\), attained with equal weight in rays parallel and perpendicular to the specified axis (\(Q_1=2/3\), \(Q_2=-1/3\)). Putting 90\% of the weight in one group retains only 36\% of that information and increases the standard error by a factor \(5/3\). Equal numbers of observations give equal weight only if their mean \(g_e^2/\sigma_e^2\) is the same.

Calibration can change this conclusion. Suppose each group has its own unconstrained timing offset and \(g_e\) is constant within each group. Both physical columns are then constant within each group and the two offsets absorb them completely, even for the parallel and perpendicular geometry. A variation of \(g_e\) within each group, as the impact parameter changes along a conjunction arc, supplies within-group contrasts. For the two-group example, nonzero weighted variation in both groups and distinct \(Q\) values restore rank when group offsets are the only extra nuisances. For correlated errors or additional fitted parameters, whiten all columns and compute the squared norm of the quadrupole column after projecting out the joint nuisance and monopole columns. Equation~\eqref{eq:angularinfo} is the calibrated special case. A coherent Doppler study would first apply its two-leg, count-interval model to obtain the relevant columns.

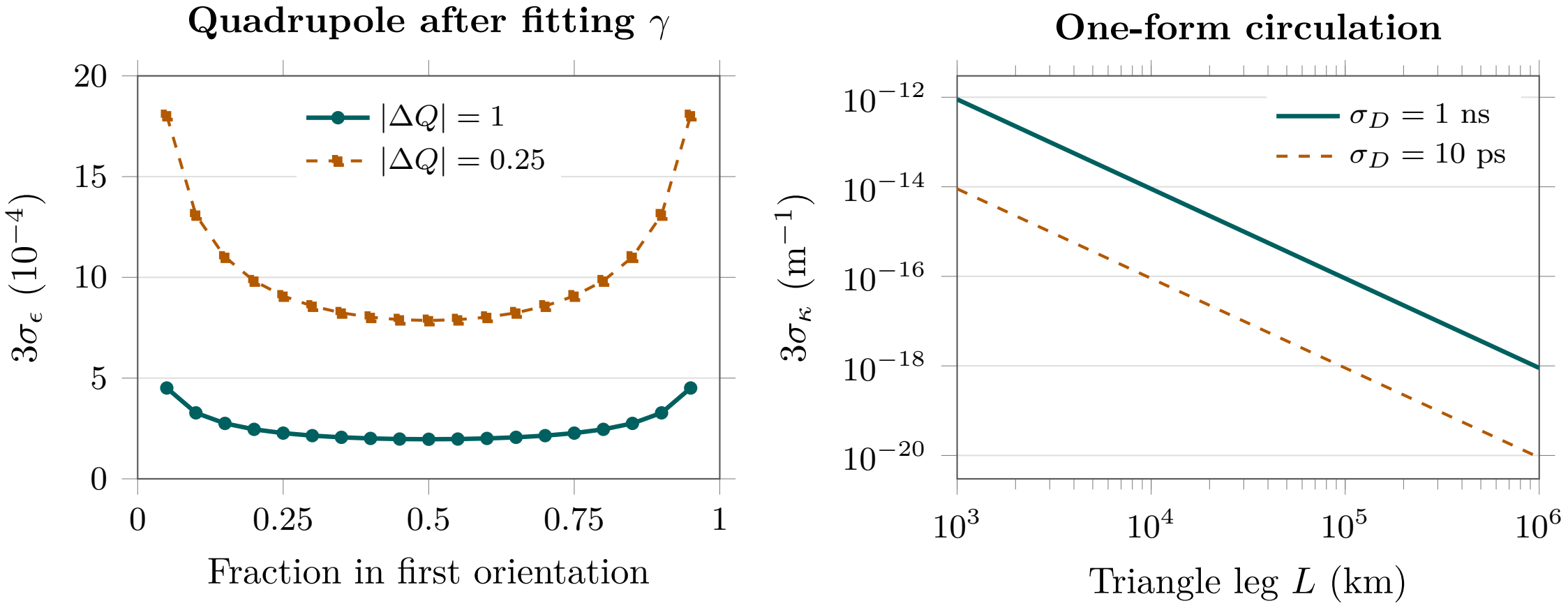
\begin{figure}[htbp]
\centering
\begin{tikzpicture}
\begin{groupplot}[reviewplot,group style={group size=2 by 1,horizontal sep=2.25cm},
 width=.43\linewidth,height=5.4cm]
\nextgroupplot[title={Quadrupole after fitting $\gamma$},xlabel={Fraction in first orientation},
 ylabel={$3\sigma_\epsilon$ ($10^{-4}$)},xmin=0,xmax=1,ymin=0,ymax=20,
 xtick={0,.25,.5,.75,1},ytick={0,5,10,15,20},
 legend style={at={(.5,.97)},anchor=north}]
\addplot[revsolid,mark=*,mark size=1.2pt,domain=.05:.95,samples=19]
 {0.9824292288/sqrt(x*(1-x))};
\addlegendentry{$|\Delta Q|=1$}
\addplot[revdash,mark=square*,mark size=1.2pt,domain=.05:.95,samples=19]
 {3.929716915/sqrt(x*(1-x))};
\addlegendentry{$|\Delta Q|=0.25$}
\nextgroupplot[title={One-form circulation},xlabel={Triangle leg $L$ (km)},
 ylabel={$3\sigma_\kappa$ (m$^{-1}$)},xmode=log,ymode=log,
 xmin=1000,xmax=1000000,ymin=3e-21,ymax=3e-12,
 xtick={1e3,1e4,1e5,1e6},ytick={1e-20,1e-18,1e-16,1e-14,1e-12},
 legend style={at={(.97,.97)},anchor=north east}]
\addplot[revsolid] coordinates {(1e3,8.99377374e-13) (1e6,8.99377374e-19)};
\addlegendentry{$\sigma_D=1$ ns}
\addplot[revdash] coordinates {(1e3,8.99377374e-15) (1e6,8.99377374e-21)};
\addlegendentry{$\sigma_D=10$ ps}
\end{groupplot}
\end{tikzpicture}
\caption{Conditional three-standard-error scales. Left: each of 20 independent measurements is a difference between two calibrated one-way timing residuals at impact parameters \(d\) and \(2d\). The 1 ns is the standard uncertainty of each such difference; the monopole-response change is $\Delta g=-6.83\,\upmu$s (Section~\ref{sec:degeneracies}). Symbols show integer allocations between two orientations. Right: the 1 ns and 10 ps are standard uncertainties of \(D=T_+-T_-\) after correcting the two complete counter-circulations for motion, rotation and instrumental effects. Each curve holds that uncertainty fixed as \(L\) varies.}
\label{fig:detectability}
\end{figure}

\subsubsection{Two-Group Derivation for Figure~\ref{fig:detectability}}
In the left panel, one observation is the change in a calibrated one-way timing residual between two epochs at the same orientation, as the impact parameter increases from \(d\) to \(2d\). A clock offset common to both epochs cancels. At fixed endpoint radii in the near-conjunction approximation, the change in monopole response is \(\Delta g=g(2d)-g(d)=-2(GM_\odot/c^3)\ln 2=-6.83\,\upmu{\rm s}\). For orientation \(i=1,2\) and contrast \(j\), the linearized measurement is
\[
 r_{ij}=\Delta g(\delta\gamma-\epsilon Q_i)+e_{ij},\qquad
 Q_i=(\hat{\bm n}_i\cdot\hat{\bm n}_0)^2-\tfrac13 .
\]
Here, \(e_{ij}\) has zero mean and standard deviation \(\sigma_t\). The assumed \(\sigma_t=1\) ns is the one-standard-deviation uncertainty of this \emph{completed two-epoch difference}. For example, independent epoch errors of equal size \(s\) give \(\sigma_t=\sqrt{2}\,s\); correlated epoch errors require their covariance.

Let \(n_1=Mf\) and \(n_2=M(1-f)\) independent contrasts be allocated to the two groups. Their means \(\bar r_i\) have variances \(\sigma_t^2/n_i\). Subtracting the means removes the common \(\delta\gamma\) term. With \(\Delta Q=Q_1-Q_2\),
\begin{align*}
 \bar r_1-\bar r_2 &=-\Delta g\,\epsilon\,\Delta Q+(\bar e_1-\bar e_2),\\
 \operatorname{Var}(\bar r_1-\bar r_2)
 &=\sigma_t^2\left(\frac{1}{n_1}+\frac{1}{n_2}\right)
 =\frac{\sigma_t^2}{Mf(1-f)} .
\end{align*}
The estimator is \(\hat\epsilon=-(\bar r_1-\bar r_2)/(\Delta g\,\Delta Q)\). Its three-standard-error scale, the equal-weight case of Equation~\eqref{eq:angularinfo}, is
\[
 3\sigma_\epsilon=\frac{3\sigma_t}{|\Delta g|\,|\Delta Q|\,\sqrt{Mf(1-f)}}.
\]
For \(M=20\) and \(|\Delta Q|=1\), a 10--10 split gives \(1.96\times10^{-4}\), while an 18--2 split gives \(3.27\times10^{-4}\). At equal allocation, lowering \(|\Delta Q|\) to 0.25 raises the scale to \(7.86\times10^{-4}\). With either group empty or \(\Delta Q=0\), the two parameters cannot be separated. Unmodeled drift between epochs or shared ephemeris and plasma errors require the joint nuisance fit and covariance in Section~\ref{sec:sensitivity}.

In the right panel, the observable is \(D=T_+-T_-\), the corrected time difference between two complete, oppositely directed traversals of a stationary right triangle. Its area \(L^2/2\) gives \(D=2\kappa(L^2/2)/c=\kappa L^2/c\) for uniform normal field strength \(\kappa\). Thus, \(3\sigma_\kappa=3c\sigma_D/L^2\). The 1 ns and 10 ps curves assume those \emph{one-standard-deviation uncertainties on the final difference \(D\)}, including uncertainty from clock, motion, rotation and instrumental corrections. For independent full-circuit errors, their variances add; shared corrections must be propagated with their covariance. At \(L=10^6\) km, the two curves give \(8.99\times10^{-19}\) and \(8.99\times10^{-21}\,{\rm m}^{-1}\), respectively. These are flux sensitivities conditional on the stated precision and geometry.

The observational benchmarks concern specific measurement channels. Cassini obtained \(\gamma-1=(2.1\pm2.3)\times10^{-5}\) from a fit to coherent conjunction Doppler~\cite{Bertotti2003}. During an early BepiColombo cruise test at 0.29 au, the Mercury Orbiter Radio Science Experiment (MORE) reported centimeter-level two-way range measurements with 4.2 s integration~\cite{Cappuccio2020}. Neither result supplies the post-fit uncertainty of an anchored one-way contrast or a multi-spacecraft loop. That conversion requires the appropriate clocks, event geometry, covariance and nuisance fit.

\subsubsection{Riemannian Mimicry}
A first-order quadrupolar residual can equally
be generated by a perturbation $\delta a_{ij}$ of a Riemannian optical
metric, since
$\delta\sqrt{a_{ij}y^iy^j}=\delta a_{ij}y^iy^j/(2|y|)$ contains the same
angular dependence. A quadrupolar signature alone therefore cannot
establish genuinely non-Riemannian (Finslerian) propagation; within the
photon sector, stationary-metric gravitomagnetism and a fundamental
Randers one-form are likewise indistinguishable. A stationary metric can realize any admissible Randers pair. Comparing photons with clock transport or orbital motion therefore requires a specified matter-sector theory, trajectory, and clock calibration. Such comparisons test a chosen coupling hypothesis.

\subsubsection{Clock Transport as a Test of Matter--Photon Universality}
Stationary Randers optics determines a light-travel time. To test a possible material-clock response, introduce an additional phenomenological hypothesis~\cite{SilvaRanders2017}. Suppose a stationary spatial one-form \(a\) contributes \(\lambda_\gamma\int a/c\) to optical travel time and \(\lambda_C\int a/c\) to a transported clock's reading. The clock coefficient is independent and can vanish even for nonzero \(\lambda_\gamma\). Let identical clocks travel opposite laps of a stationary ring and reunite at the station that times counterpropagating light pulses. Local clock comparisons at departure and reunion give the accumulated difference. After correcting for ordinary rotation, velocity and gravitational potential, the two signed differences are \(2\lambda_\gamma\oint a/c\) and \(2\lambda_C\oint a/c\). Their ratio tests a relative coupling when the flux is shared, the optical residual is resolved and rotation is independently calibrated. Iodine clocks have maintained continuous operation at sea~\cite{Roslund2024}. Applying their measured stability to a reunion experiment would also require bounding rate shifts correlated with travel direction, which can reproduce the clock signal.

\subsection{From Ideal Links to Tracking Data}
\label{sec:tracking}

Cassini and the Time Transfer by Laser Link (T2L2) experiment on Jason-2 illustrate the dependence on the recorded observable. At solar conjunction, Cassini's coherent radio link measured the change of the round-trip propagation delay through a frequency shift~\cite{Bertotti2003}. A constant delay contributes no such shift. The redshift analysis of T2L2 instead used triplets comprising ground emission, spacecraft detection and ground return timestamps. The onboard timestamp retains a spacecraft-clock term, and the calibration of instrumental delays enters the comparison~\cite{Ruby2026}. Even if the spatial paths were identical, these two experiments would have different design matrices. Their reported uncertainties refer to different physical parameters.

A practical extension of the angular example is to compare alternative conjunction schedules for the same total observing time. Compute a modeled count or tag for each actual event sequence, propagate the same covariance model for each schedule, and project both physical columns against arc-dependent clock, plasma and orbit terms. Reporting the surviving information on \(\epsilon\) with and without those nuisance terms would distinguish a loss from poor orientation coverage from one caused by calibration. Recovering injected signals on held-out arcs would then test whether the linear calculation describes the full timing fit.

\section{Prospective Applications: Moving Sources and Mass Flows}
\label{sec:prospective}

{The
 following compact-mass and distributed-flow examples are prospective. We give their timing templates and identify the calibrations and tracking-data tests needed to establish a detection capability.}

\subsection{Transit Signals from Compact Moving Masses}
\label{sec:transits}

A compact mass $M$ crossing near a line of sight imprints the
time-dependent version of Equation~\eqref{eq:logformula}: with
$d(t)^{2}=d_{\min}^{2}+v_\perp^{2}(t-t_0)^{2}$ and transit timescale
$\tau=d_{\min}/v_\perp$,
\begin{equation}
\Delta T_{\rm even}^{\rm grav}(t)=\frac{2GM}{c^{3}}
\Big[\Lambda_0-\ln\!\big(1+(t-t_0)^{2}/\tau^{2}\big)\Big],
\qquad
\frac{\Delta T_{\rm odd}^{\rm grav}(t)}{\Delta T_{\rm even}^{\rm grav}(t)}\simeq-\frac{v_\parallel}{c},
\label{eq:template}
\end{equation}
where \(\Lambda_0\) is the conjunction logarithm at \(t_0\). Both \(\Delta T^{\rm grav}\) terms are gravitational delays relative to the flat-space flight time \(R/c\). The ratio isolates the leading velocity prefactor of Equation~\eqref{eq:kopeikin} for a formal reversal holding $r_A$, $r_B$ and $R_{\rm rel}$ fixed in the logarithm. The full even time in Equation~\eqref{eq:evenodd} includes \(R/c\). In an actual exchange, different sampling epochs can also put part of the evolving reciprocal delay into the odd channel (Section~\ref{sec:timedep}).

The transit width gives \(d_{\min}/v_\perp\). An independent \(d_{\min}\) then fixes the transverse speed. Recovering a velocity vector requires additional nonparallel lines of sight or independent trajectory information. Isolating the longitudinal correction requires the clock and event models of Sections~\ref{sec:timedep} and~\ref{sec:gauge}.

Pulsar-timing searches for dark
substructure and primordial black holes implement the even channel and are
an active literature~\cite{Dror2019,Ramani2020,Larchenkova1995};
their universal caution transfers: timing fits~\cite{Edwards2006} absorb
low-order polynomials, so the usable amplitude is the non-polynomial residual of the
template, of order $2GM/c^{3}\times\mathcal O(1)$---about
$10\,\upmu\text{s}\,(M/M_\odot)$---not the $\Lambda_0\sim30$-enhanced value.
The surviving amplitude depends on the observing span, sampling and fitted nuisance functions. A forecast must project the sampled template through that fit.

\subsection{Channel Arithmetic: Why the Observable Must Be Declared}
\label{sec:channels}

For \(M=10^{13}\)~kg, \(GM/c^3=2.48\times10^{-23}\)~s. To compare observables, we take a fractional-frequency scale \(\sigma_y=10^{-18}\). This number alone specifies neither a time-delay uncertainty nor a detection threshold. Table~\ref{tab:channels} gives idealized scales before an orbit or clock fit.

\begin{table}[htbp]
\footnotesize
\caption{Signal scales for a point mass of \(10^{13}\) kg. All distances are from the source center; $T$ is the integration time and $d_E$ the endpoint distance. The illustrative fractional-frequency scale is $\sigma_y=10^{-18}$. The clock-rate entries assume a calibrated comparison. The Doppler scale assumes negligible acceleration of the reference endpoint and neglects fitting losses.}
\begin{tabularx}{\textwidth}{LLL}
\toprule
\textbf{Observable} & \textbf{Model and Geometry }& \textbf{Illustrative Scale}\\ \midrule
Single clock rate & \(GM/(c^2r)\) relative to a distant reference & \(\sigma_y\) at \(r=7.4\)~km\\
Two-clock rate difference & \((GM/c^2)[1/r-1/(r+L)]\), radial baseline \(L=10^4\) km & \(\sigma_y\) at near-end distance \(r\simeq7.4\) km\\
Endpoint Doppler & \(GMT/(c\,d_E^2)\), constant line-of-sight acceleration for 30~days & \(\sigma_y\) at \(d_E\simeq2.4\times10^6\) km\\
One-way propagation & \(2GM\Lambda/c^3\) in general relativity & \(4.95\times10^{-23}\) s per unit logarithm \(\Lambda\)\\
\bottomrule
\end{tabularx}

\label{tab:channels}
\end{table}

The usual gradient estimate \(GML/(c^2r^2)\) for the differential rate requires \(L\ll r\). Applying it to this example would place the source roughly \(270\) km away, inside the assumed baseline scale, outside the approximation. The finite-baseline expression in the table follows directly from the two endpoint potentials. A source's finite size also limits accessible approaches. For an actual flyby, the Doppler observable is proportional to the time integral of the \emph{differential} line-of-sight acceleration. Treating acceleration as constant over a month requires the geometry to change little during that interval. For a fixed waveform and sampling, a linear signal proportional to \(M\) gives a threshold mass proportional to the assumed noise amplitude. The proportionality factor depends on which observable is formed and which nuisance parameters are fitted.

\subsection{Distributed Flows as a Tomography Concept}
\label{sec:tomography}

Replacing the point mass by a density $\rho(\bx,t)$ and current
$\bj=\rho\bv$, Equation~\eqref{eq:nullray} becomes a pair of linear kernels,
\begin{equation}
\delta T_{AB}
=\frac{1+\gamma}{c^{3}}\int_0^R U\big(x(\ell),t_A+\ell/c\big)\,\dd\ell
\;-\;\frac{4}{c^{4}}\int_0^R \bm V\!\cdot\!\bn\,\dd\ell ,
\label{eq:kernels}
\end{equation}
where \(U(\bx,t)=G\int \rho(\bx',t)/|\bx-\bx'|\,\dd^3x'\) and \(\bm V(\bx,t)=G\int\bj(\bx',t)/|\bx-\bx'|\,\dd^3x'\) at leading near-zone order. For the distributed-flow application, we use GR with $\gamma=1$ in harmonic coordinates $x^0=ct$. To the orders used here, $g_{00}=-1+2U/c^2$, $g_{ij}=(1+2U/c^2)\delta_{ij}$ and $g_{0i}=-4V_i/c^3$~\cite{Soffel2003}. These components give the scalar coefficient $2$ and the signed current coefficient $-4$ in Equation~\eqref{eq:kernels}. We retain $1+\gamma$ in the displayed scalar term to facilitate comparison with the monopole tests above. A fit in a more general PPN model would require specifying its vector potentials and coordinate gauge~\cite{Will2006}. Both integrands are evaluated along the same spacetime ray. The transform is linear in the density and current, which obey \(\partial_t\rho+\nabla\cdot\bj=0\). A ballistic model can further relate both fields to an initial phase-space distribution in the solar potential. At matched geometry, the density kernel contributes to \(\Delta T_{\rm even}^{\rm grav}\) and the projected current to \(\Delta T_{\rm odd}^{\rm grav}\). For time-tagged paths, the evolving scalar contribution must also be propagated and fitted on each leg. Open questions include singular-value decay of the kernels on realistic link sets, basis choice,
regularization against the physical constraints, and---before any of
that---the identifiability census of Section~\ref{sec:degeneracies} run on
the actual network geometry. Related clock-network sensing concepts exist
in other sectors (notably dark-matter searches with GNSS clock
correlations~\cite{DerevPospelov2014,Roberts2017}),
and their analysis discipline---declared channel, declared noise model,
blind injection tests---is the standard such a program must meet.

\subsection{Validation Requirements}
\label{sec:validation}

Because this section's concepts live upstream of data, the honest
deliverable is the checklist their simulations must pass:
\begin{enumerate}
\item \emph{Static limit}: the time-dependent forward model must
reproduce Equation~\eqref{eq:logformula} as $v\to0$ to the accuracy of the integration and the retained perturbative order for
random endpoint geometries.
\item \emph{Sector separation}: clock-rate terms validate against the GPS
budget of Section~\ref{sec:rates}; propagation terms carry the full
$(1+\gamma)$ of Section~\ref{sec:halves}---the two sectors differ by the
factor of two that rate-based reasoning misses and must be tested
independently.
\item \emph{Parity}: verify cancellation of the stationary one-form for a retraced path, then propagate the outbound and return legs separately with moving endpoints and an evolving source.
\item \emph{Gauge}: on a static network, inject an exact one-form and verify its absorption into free clock offsets. For a closed cycle with nonzero circulation, verify that the modeled residual survives differencing.

\item \emph{Aliasing}: odd-channel pipelines must demonstrate the
even-waveform subtraction of Section~\ref{sec:timedep} on synthetic
time-dependent fields before claiming current sensitivity.
\item \emph{Slope}: sensitivity curves must exhibit, or explain
departures from, the unit-slope diagnostic of Section~\ref{sec:channels}.
\end{enumerate}
These checks can be carried out on simulated observations before a coupling or a detectable mass range is inferred from tracking data. Each item maps onto an object of Section~\ref{sec:sensitivity}: items 1--3 validate the forward model that generates the columns of $H$; item 4 verifies that exact forms lie in the span of the nuisance matrix $N$ while cycle combinations survive the projection $(I-NN^{+})$; items 5 and 6 exercise the projected sensitivity itself against injected signals.

\section{Discussion and Future Directions}
\label{sec:open}

Several questions sit squarely between the established and the
prospective.

\emph{(1)
 Odd-sector census for realistic architectures}:
given the actual link sets of plausible missions (GNSS augmentation,
optical time transfer, pulsar arrays), what is the projected sensitivity
$(I-NN^{+})H$ to $\dd b$ and to circulations, with platform rotation and
ephemeris nuisances included?

\emph{(2) Time-dependent identifiability}:
Equation~\eqref{eq:endpointgauge} gives the coordinate and conformal ambiguities at the linearized level. For a mission in which each signal samples the evolving field at successive events along its path, which additional combinations of a time-varying potential and current become indistinguishable after orbit and clock fitting?

\emph{(3) Parametrized odd-sector families}: which radial and angular profiles of a solar one-form produce distinguishable conjunction signatures after clock, plasma and ephemeris terms are fitted? Relating a phenomenological profile to a coefficient in the Standard-Model Extension requires a specified gravitational theory.

\emph{(4) Matter--photon universality}: what independent rotation and clock calibrations would allow a mission to implement the comparison in Section~\ref{sec:degeneracies}?

\emph{(5)
Media}: solar-plasma delays are chromatic and dual-frequency separable in
principle, but their stochastic residuals set the real conjunction noise
floor and deserve a modern characterization against the templates in
Section~\ref{sec:transits} (see Ref.~\cite{BertottiGiampieri1998} for the
coronal-plasma Doppler model).

\emph{(6) Mission context}: proposals for
relativity-grade clocks on spacecraft and dedicated optical clocks in
space~\cite{SpacecraftClocks2014,OpticalClockSpace2021}
provide the natural platforms on which the network questions above become
concrete, as do mission concepts targeting the delay observable directly
(the Laser Astrometric Test of Relativity, LATOR; the Astrodynamical Space Test of Relativity using Optical Devices, ASTROD; Odyssey; the Search for Anomalous Gravitation using Atomic Sensors, SAGAS; and the Beyond Einstein Advanced Coherent Optical Network, BEACON~\cite{TuryshevShao2007,Appourchaux2008,Christophe2009,Wolf2009,Turyshev2008beacon}),
relativistic analyses of one-way navigation~\cite{Bahder2003}, and
pulsar-based autonomous navigation~\cite{Becker2013}. The Station Explorer for X-ray Timing and Navigation Technology (SEXTANT) experiment demonstrated onboard navigation using pulsar arrival times in Earth orbit~\cite{SEXTANT}. That result establishes a navigation use of timing. Recovering a perturbation in the propagation geometry from similar data would require the additional sensitivity analysis in Section~\ref{sec:sensitivity}.

\section{Conclusions}
\label{sec:conclusion}

Interplanetary tracking combines endpoint proper-time readings with a propagation calculation between specified events. In the static weak-field model, the clock at rest samples \(g_{00}\), whereas the first-order monopole light time depends on \(1+\gamma\). Stationary optical geometry explains why a one-form cancels on an exactly retraced path and why its circulation can survive a closed-path comparison. For moving endpoints and time-dependent sources, both legs of the observable require an event model.

For the calibrated quadrupole example, Equation~\eqref{eq:angularinfo} quantifies the gain from splitting observations between distinct orientations. With independent arc offsets, changes in the link response within each arc also matter. An evolving reciprocal delay introduces a separate limitation in directional comparisons. For proposed measurements of moving masses and distributed flows, the practical next step is to compute these projected signatures along a specified mission trajectory with measured noise and calibration uncertainties. A finite timing network constrains only those combinations of optical geometry that its rays sample, that survive the freedom to resynchronize clocks, and that remain distinguishable after fitting clock, ephemeris and propagation parameters.

\section*{Funding}
{This
 research received no external funding.}

\section*{Data Availability Statement}
{No new observational data were created or analyzed. The numerical examples and analytical plots follow from the equations, constants and assumptions given in the text and captions. The plotting expressions are included in the LaTeX source.}

\section*{Acknowledgments}
{Discussions with Don V.~Black on navigation and the geometric
interpretation of inverse problems, and with John Wright on numerical
timing simulation, are gratefully acknowledged. {During the preparation and revision of this work, the author used OpenAI Codex (GPT-6) and Anthropic Claude to assist with technical and editorial review, analytical development of the angular-coverage example, analytical plots, numerical and bibliographic checks, and manuscript preparation. The author has reviewed and edited the AI-assisted material, checked the derivations, numerical values and references, and takes full responsibility for the content of this publication.}}

\section*{Conflicts of Interest}
{The author declares no conflicts of interest.}


\begingroup
\small
\begin{thebibliography}{999}

\bibitem{Moyer2003}
Moyer, T.D. \emph{Formulation for Observed and Computed Values of Deep Space Network Data Types for Navigation}; Wiley: Hoboken, NJ, USA, 2003. \url{https://doi.org/10.1002/0471728470}.

\bibitem{ThorntonBorder2000} Thornton, C.L.; Border, J.S. \emph{{Radiometric Tracking Techniques for Deep Space Navigation}}; Wiley: Hoboken, NJ, USA, 2003. \url{https://doi.org/10.1002/0471728454}.

\bibitem{GHWW2009} Gibbons, G.W.; Herdeiro, C.A.R.; Warnick, C.M.; Werner, M.C. {Stationary metrics and optical Zermelo-Randers-Finsler geometry}. \emph{Phys. Rev. D} \textbf{2009}, \emph{79}, 044022. \url{https://doi.org/10.1103/physrevd.79.044022}.

\bibitem{Perlick2000} Perlick, V. \emph{{Ray Optics, Fermat's Principle, and Applications to General Relativity}}; Springer: Berlin, Germany, 2000. \url{https://doi.org/10.1007/3-540-46662-2}.

\bibitem{Randers1941} Randers, G. {On an Asymmetrical Metric in the Four-Space of General Relativity}. \emph{Phys. Rev.} \textbf{1941}, \emph{59}, 195--199. \url{https://doi.org/10.1103/physrev.59.195}.

\bibitem{TeyssandierLPL2008} Teyssandier, P.; Le Poncin-Lafitte, C. {General post-Minkowskian expansion of time transfer functions}. \emph{Class. Quantum Gravity} \textbf{2008}, \emph{25}, 145020. \url{https://doi.org/10.1088/0264-9381/25/14/145020}.

\bibitem{Hees2013} Hees, A.; Bertone, S.; Le Poncin-Lafitte, C. {Relativistic formulation of coordinate light time, Doppler, and astrometric observables up to the second post-Minkowskian order}. \emph{Phys. Rev. D} \textbf{2014}, \emph{89}, 064045. \url{https://doi.org/10.1103/physrevd.89.064045}.

\bibitem{Rovelli2002} Rovelli, C. {GPS observables in general relativity}. \emph{Phys. Rev. D} \textbf{2002}, \emph{65}, 044017. \url{https://doi.org/10.1103/physrevd.65.044017}.

\bibitem{Coll2013} Tartaglia, A. Relativistic space-time positioning: Principles and strategies. \emph{arXiv} \textbf{2012}, arXiv:1212.0429.

\bibitem{Bini2008} Bini, D.; Geralico, A.; Ruggiero, M.L.; Tartaglia, A. {Emission versus Fermi coordinates: Applications to relativistic positioning systems}. \emph{Class. Quantum Gravity} \textbf{2008}, \emph{25}, 205011. \url{https://doi.org/10.1088/0264-9381/25/20/205011}.

\bibitem{deHoop2026} de Hoop, M.V.; Ilmavirta, J.; Kykk\"anen, A.; Saksala, T. Stable recovery of a simple irreversible Finsler geometry from travel time data. \emph{arXiv} \textbf{2026}, arXiv:2606.25138.

\bibitem{Monkkonen2020} Mönkkönen, K. {Boundary rigidity for Randers metrics}. \emph{Ann. Fenn. Math.} \textbf{2022}, \emph{47}, 89--102. \url{https://doi.org/10.54330/afm.112492}.

\bibitem{IAU2015} Mamajek, E.E.; Pr\v{s}a, A.; Torres, G.; Harmanec, P.; Asplund, M.; Bennett, P.D.; Capitaine, N.; Christensen-Dalsgaard, J.; Depagne, E.; Folkner, W.M.; et al. {IAU 2015 Resolution B3 on recommended nominal conversion constants for selected solar and planetary properties}. \emph{arXiv} \textbf{2015}, arXiv:1510.07674.

\bibitem{BaoChernShen} Bao, D.; Chern, S.-S.; Shen, Z. \emph{{An Introduction to Riemann--Finsler Geometry}}; Springer: New York, NY, USA, 2000. \url{https://doi.org/10.1007/978-1-4612-1268-3}.

\bibitem{Soffel2003} Soffel, M.; Klioner, S.A.; Petit, G.; Wolf, P.; Kopeikin, S.M.; Bretagnon, P.; Brumberg, V.A.; Capitaine, N.; Damour, T.; Fukushima, T.;
 et al. {The IAU 2000 Resolutions for Astrometry, Celestial Mechanics, and Metrology in the Relativistic Framework: Explanatory Supplement}. \emph{ Astron. J.} \textbf{2003}, \emph{126}, 2687--2706. \url{https://doi.org/10.1086/378162}.

\bibitem{PetitLuzum2010} Petit, G.; Luzum, B. (Eds.) {{IERS Conventions (2010)}}. IERS Technical Note 36, Frankfurt am Main (2010). Available online: \url{https://www.iers.org/iers/en/publications/technicalnotes/tn36} (accessed on 12 December 2026).

\bibitem{AVS1998} {Anderson, R.; Vetharaniam, I.; Stedman, G.E. {Conventionality of synchronisation, gauge dependence and test theories of relativity}. \emph{Phys. Rep.} \textbf{1998}, \emph{295}, 93--180.} \url{https://doi.org/10.1016/S0370-1573(97)00051-3}.

\bibitem{Ashby2003} Ashby, N. {Relativity in the Global Positioning System}. \emph{Living Rev. Relativ.} \textbf{2003}, \emph{6}, 1. \url{https://doi.org/10.12942/lrr-2003-1}.

\bibitem{Vessot1980} Vessot, R.F.C.; Levine, M.W.; Mattison, E.M.; Blomberg, E.L.; Hoffman, T.E.; Nystrom, G.U.; Farrel, B.F.; Decher, R.; Eby, P.B.; Baugher, C.R.; et al. {Test of Relativistic Gravitation with a Space-Borne Hydrogen Maser}. \emph{Phys. Rev. Lett.} \textbf{1980}, \emph{45}, 2081--2084. \url{https://doi.org/10.1103/physrevlett.45.2081}.

\bibitem{Delva2018} Delva, P.; Puchades, N.; Schönemann, E.; Dilssner, F.; Courde, C.; Bertone, S.; Gonzalez, F.; Hees, A.; Le Poncin-Lafitte, C.; Meynadier, F.; et al. {Gravitational Redshift Test Using Eccentric Galileo Satellites}. \emph{Phys. Rev. Lett.} \textbf{2018}, \emph{121}, 231101. \url{https://doi.org/10.1103/physrevlett.121.231101}.

\bibitem{Herrmann2018} Herrmann, S.; Finke, F.; Lülf, M.; Kichakova, O.; Puetzfeld, D.; Knickmann, D.; List, M.; Rievers, B.; Giorgi, G.; Günther, C.; et al. {Test of the Gravitational Redshift with Galileo Satellites in an Eccentric Orbit}. \emph{Phys. Rev. Lett.} \textbf{2018}, \emph{121}, 231102. \url{https://doi.org/10.1103/physrevlett.121.231102}.

\bibitem{Blanchet2001} Blanchet, L.; Salomon, C.; Teyssandier, P.; Wolf, P. {Relativistic theory for time and frequency transfer to order $c^{-3}$}. \emph{Astron. Astrophys.} \textbf{2001}, \emph{370}, 320--329. \url{https://doi.org/10.1051/0004-6361:20010233}.

\bibitem{Linet2002} Linet, B.; Teyssandier, P. {Time transfer and frequency shift to the order $1/c^4$ in the field of an axisymmetric rotating body}. \emph{Phys. Rev. D} \textbf{2002}, \emph{66}, 024045. \url{https://doi.org/10.1103/physrevd.66.024045}.

\bibitem{PetitWolf2005} Petit, G.; Wolf, P. {Relativistic theory for time comparisons: a review}. \emph{Metrologia} \textbf{2005}, \emph{42}, S138--S144. \url{https://doi.org/10.1088/0026-1394/42/3/s14}.

\bibitem{Cacciapuoti2009} Cacciapuoti, L.; Salomon, C. {Space clocks and fundamental tests: The ACES experiment}. \emph{ Eur. Phys. J. Spec. Top.} \textbf{2009}, \emph{172}, 57--68. \url{https://doi.org/10.1140/epjst/e2009-01041-7}.

\bibitem{ESAACES} European Space Agency. ACES Finds Its Home in Orbit. 2025. Available online: \url{https://www.esa.int/articles/about-us/directorates/human-and-robotic-exploration/aces-finds-its-home-in-orbit} (accessed on 12 December 2026).

\bibitem{DSAC} Burt, E.A.; Prestage, J.D.; Tjoelker, R.L.;          Enzer, D.G.; Kuang, D.; Murphy, D.W.;   Robison, D.E.; Seubert, J.M.; Wang, R.T.; Ely, T.A. {Demonstration of a trapped-ion atomic clock in space}. \emph{Nature} \textbf{2021}, \emph{595}, 43--47. \url{https://doi.org/10.1038/s41586-021-03571-7}.

\bibitem{Ludlow2015} Ludlow, A.D.; Boyd, M.M.; Ye, J.; Peik, E.; Schmidt, P.O. {Optical atomic clocks}. \emph{Rev. Mod. Phys.} \textbf{2015}, \emph{87}, 637--701. \url{https://doi.org/10.1103/revmodphys.87.637}.

\bibitem{Bothwell2022} Bothwell, T.; Kennedy, C.J.; Aeppli, A.;            Kedar, D.; Robinson, J.M.; Oelker, E.;    Staron, A.; Ye, J.    {Resolving the gravitational redshift across a millimetre-scale atomic sample}. \emph{Nature} \textbf{2022}, \emph{602}, 420--424. \url{https://doi.org/10.1038/s41586-021-04349-7}.

\bibitem{Bertotti2003} Bertotti, B.; Iess, L.; Tortora, P. {A test of general relativity using radio links with the Cassini spacecraft}. \emph{Nature} \textbf{2003}, \emph{425}, 374--376. \url{https://doi.org/10.1038/nature01997}.

\bibitem{Shapiro1964} Shapiro, I.I. {Fourth Test of General Relativity}. \emph{Phys. Rev. Lett.} \textbf{1964}, \emph{13}, 789--791. \url{https://doi.org/10.1103/physrevlett.13.789}.

\bibitem{Shapiro1968} Shapiro, I.I.; Pettengill, G.H.; Ash, M.E.;   Stone, M.L.; Smith, W.B.; Ingalls, R.P.; Brockelman, R.A.    {Fourth Test of General Relativity: Preliminary Results}. \emph{Phys. Rev. Lett.} \textbf{1968}, \emph{20}, 1265--1269. \url{https://doi.org/10.1103/physrevlett.20.1265}.

\bibitem{Shapiro1971} Shapiro, I.I.; Ash, M.E.; Ingalls, R.P.;           Smith, W.B.; Campbell, D.B.; Dyce, R.B.; Jurgens, R.F.; Pettengill, G.H.   {Fourth Test of General Relativity: New Radar Result}. \emph{Phys. Rev. Lett.} \textbf{1971}, \emph{26}, 1132--1135. \url{https://doi.org/10.1103/physrevlett.26.1132}.

\bibitem{Anderson1975} Anderson, J.D.; Esposito, P.B.; Martin, W.; Thornton, C.L.; Muhleman, D.O. {Experimental test of general relativity using time-delay data from Mariner 6 and Mariner 7}. \emph{Astrophys. J.} \textbf{1975}, \emph{200}, 221. \url{https://doi.org/10.1086/153779}.

\bibitem{Reasenberg1979} Reasenberg, R.D.; Shapiro, I.I.; MacNeil, P.E.;           Goldstein, R.B.; Breidenthal, J.C.; Brenkle, J.P.; Cain, D.L.; Kaufman, T.M.; Komarek, T.A.; Zygielbaum, A.I.      {Viking relativity experiment---Verification of signal retardation by solar gravity}. \emph{ Astrophys. J.} \textbf{1979}, \emph{234}, L219--L221. \url{https://doi.org/10.1086/183144}.

\bibitem{BertottiGiampieri1992} Bertotti, B.; Giampieri, G. {Relativistic effects for Doppler measurements near solar conjunction}. \emph{Class. Quantum Gravity} \textbf{1992}, \emph{9}, 777--793. \url{https://doi.org/10.1088/0264-9381/9/3/016}.

\bibitem{Shapiro1966} Shapiro, I.I.; Ash, M.E.; Tausner, M.J. {Radar Verification of the Doppler Formula}. \emph{Phys. Rev. Lett.} \textbf{1966}, \emph{17}, 933--935. \url{https://doi.org/10.1103/physrevlett.17.933}.

\bibitem{Refsdal1964} Refsdal, S. {On the Possibility of Determining Hubble's Parameter and the Masses of Galaxies from the Gravitational Lens Effect}. \emph{Mon. Not. R. Astron. Soc.} \textbf{1964}, \emph{128}, 307--310. \url{https://doi.org/10.1093/mnras/128.4.307}.

\bibitem{TreuMarshall2016} Treu, T.; Marshall, P.J. {Time delay cosmography}. \emph{ Astron. Astrophys. Rev.} \textbf{2016}, \emph{24}, 11. \url{https://doi.org/10.1007/s00159-016-0096-8}.

\bibitem{Will2006} Will, C.M. {The Confrontation between General Relativity and Experiment}. \emph{Living Rev. Relativ.} \textbf{2006}, \emph{9}, 3. \url{https://doi.org/10.12942/lrr-2006-3}.

\bibitem{Post1967} Post, E.J. {Sagnac Effect}. \emph{Rev. Mod. Phys.} \textbf{1967}, \emph{39}, 475--493. \url{https://doi.org/10.1103/revmodphys.39.475}.

\bibitem{SoffelHan2015} {Soffel, M.H.; Han, W.-B.} {The gravitational time delay in the field of a slowly moving body with arbitrary multipoles}. \emph{Phys. Lett. A} \textbf{2015}, \emph{379}, 233--236. \url{https://doi.org/10.1016/j.physleta.2014.11.047}.

\bibitem{Kopeikin2001} Kopeikin, S.M. {Testing the Relativistic Effect of the Propagation of Gravity by Very Long Baseline Interferometry}. \emph{ Astrophys. J.} \textbf{2001}, \emph{556}, L1--L5. \url{https://doi.org/10.1086/322872}.

\bibitem{FomalontKopeikin2003} Fomalont, E.B.; Kopeikin, S.M. {The Measurement of the Light Deflection from Jupiter: Experimental Results}. \emph{ Astrophys. J.} \textbf{2003}, \emph{598}, 704--711. \url{https://doi.org/10.1086/378785}.

\bibitem{Will2003} Will, C.M. {Propagation Speed of Gravity and the Relativistic Time Delay}. \emph{ Astrophys. J.} \textbf{2003}, \emph{590}, 683--690. \url{https://doi.org/10.1086/375164}.

\bibitem{Klioner2003} Klioner, S.A. {Light propagation in the gravitational field of moving bodies by means of Lorentz transformation I. Mass monopoles moving with constant velocities}. \emph{Astron. Astrophys.} \textbf{2003}, \emph{404}, 783--787. \url{https://doi.org/10.1051/0004-6361:20030559}.

\bibitem{Bailey2009} Bailey, Q.G. {Time delay and Doppler tests of the Lorentz symmetry of gravity}. \emph{Phys. Rev. D} \textbf{2009}, \emph{80}, 044004. \url{https://doi.org/10.1103/physrevd.80.044004}.

\bibitem{KopeikinSchafer1999} Kopeikin, S.M.; Schäfer, G. {Lorentz covariant theory of light propagation in gravitational fields of arbitrary-moving bodies}. \emph{Phys. Rev. D} \textbf{1999}, \emph{60}, 124002. \url{https://doi.org/10.1103/physrevd.60.124002}.

\bibitem{Kopeikin2007} Kopeikin, S.M.; Polnarev, A.G.; Schäfer, G.; Vlasov, I.Y. {Gravimagnetic effect of the barycentric motion of the Sun and determination of the post-Newtonian parameter $\gamma$ in the Cassini experiment}. \emph{Phys. Lett. A} \textbf{2007}, \emph{367}, 276--280. \url{https://doi.org/10.1016/j.physleta.2007.03.036}.

\bibitem{Bertotti2008} Bertotti, B.; Ashby, N.; Iess, L. {The effect of the motion of the Sun on the light-time in interplanetary relativity experiments}. \emph{Class. Quantum Gravity} \textbf{2008}, \emph{25}, 045013. \url{https://doi.org/10.1088/0264-9381/25/4/045013}.

\bibitem{Ciufolini2004} Ciufolini, I.; Pavlis, E.C. {A confirmation of the general relativistic prediction of the Lense--Thirring effect}. \emph{Nature} \textbf{2004}, \emph{431}, 958--960. \url{https://doi.org/10.1038/nature03007}.

\bibitem{Everitt2011} Everitt, C.W.F.; DeBra, D.B.; Parkinson, B.W.;                 Turneaure, J.P.; Conklin, J.W.; Heifetz, M.I.;      Keiser, G.M.; Silbergleit, A.S.; Holmes, T.; Kolodziejczak, J.;        et al. {Gravity Probe B: Final Results of a Space Experiment to Test General Relativity}. \emph{Phys. Rev. Lett.} \textbf{2011}, \emph{106}, 221101. \url{https://doi.org/10.1103/physrevlett.106.221101}.

\bibitem{Zermelo2024} Li, Z.; Jia, J. {Generating new spacetimes through Zermelo navigation}. \emph{Phys. Rev. D} \textbf{2024}, \emph{109}, 084035. \url{https://doi.org/10.1103/physrevd.109.084035}.

\bibitem{LPH2012} Lämmerzahl, C.; Perlick, V.; Hasse, W. {Observable effects in a class of spherically symmetric static Finsler spacetimes}. \emph{Phys. Rev. D} \textbf{2012}, \emph{86}, 104042. \url{https://doi.org/10.1103/physrevd.86.104042}.

\bibitem{BaileyKostelecky2006} Bailey, Q.G.; Kostelecký, V.A. {Signals for Lorentz violation in post-Newtonian gravity}. \emph{Phys. Rev. D} \textbf{2006}, \emph{74}, 045001. \url{https://doi.org/10.1103/physrevd.74.045001}.

\bibitem{KosteleckyTasson2011} Kostelecký, V.A.; Tasson, J.D. {Matter-gravity couplings and Lorentz violation}. \emph{Phys. Rev. D} \textbf{2011}, \emph{83}, 016013. \url{https://doi.org/10.1103/physrevd.83.016013}.

\bibitem{Battat2007} Battat, J.B.R.; Chandler, J.F.; Stubbs, C.W. {Testing for Lorentz Violation: Constraints on Standard-Model-Extension Parameters via Lunar Laser Ranging}. \emph{Phys. Rev. Lett.} \textbf{2007}, \emph{99}, 241103. \url{https://doi.org/10.1103/physrevlett.99.241103}.

\bibitem{Muller2008} Müller, H.; Chiow, S.W.; Herrmann, S.; Chu, S.; Chung, K.Y. {Atom-Interferometry Tests of the Isotropy of Post-Newtonian Gravity}. \emph{Phys. Rev. Lett.} \textbf{2008}, \emph{100}, 031101. \url{https://doi.org/10.1103/physrevlett.100.031101}.

\bibitem{Chung2009} Chung, K.Y.; Chiow, S.W.; Herrmann, S.; Chu, S.; Müller, H. {Atom interferometry tests of local Lorentz invariance in gravity and electrodynamics}. \emph{Phys. Rev. D} \textbf{2009}, \emph{80}, 016002. \url{https://doi.org/10.1103/physrevd.80.016002}.

\bibitem{KosteleckyRussell} Kostelecký, V.A.; Russell, N. {Data tables for Lorentz and CPT violation}. \emph{Rev. Mod. Phys.} \textbf{2011}, \emph{83}, 11--31. \url{https://doi.org/10.1103/revmodphys.83.11}.

\bibitem{Pfeifer2019} Pfeifer, C. {Finsler spacetime geometry in physics}. \emph{Int. J. Geom. Methods Mod. Phys.} \textbf{2019}, \emph{16}, 1941004. \url{https://doi.org/10.1142/s0219887819410044}.

\bibitem{KosteleckyPLB2011} Kostelecký, V.A. {Riemann--Finsler geometry and Lorentz-violating kinematics}. \emph{Phys. Lett. B} \textbf{2011}, \emph{701}, 137--143. \url{https://doi.org/10.1016/j.physletb.2011.05.041}.

\bibitem{Triantafyllopoulos2020} Triantafyllopoulos, A.; Basilakos, S.; Kapsabelis, E.; Stavrinos, P.C. {Schwarzschild-like solutions in Finsler--Randers gravity}. \emph{ Eur. Phys. J. C} \textbf{2020}, \emph{80}, 1200. \url{https://doi.org/10.1140/epjc/s10052-020-08772-4}.

\bibitem{Kapsabelis2021} Kapsabelis, E.; Triantafyllopoulos, A.; Basilakos, S.; Stavrinos, P.C. {Applications of the Schwarzschild--Finsler--Randers model}. \emph{ Eur. Phys. J. C} \textbf{2021}, \emph{81}, 990. \url{https://doi.org/10.1140/epjc/s10052-021-09790-6}.

\bibitem{Feizmohammadi2021} Feizmohammadi, A.; Ilmavirta, J.; Oksanen, L. {The Light Ray Transform in Stationary and Static Lorentzian Geometries}. \emph{J. Geom. Anal.} \textbf{2021}, \emph{31}, 3656--3682. \url{https://doi.org/10.1007/s12220-020-00409-y}.

\bibitem{Sharafutdinov1994} Sharafutdinov, V.A. \emph{{Integral Geometry of Tensor Fields}}; VSP: Utrecht, The Netherlands, 1994. \url{https://doi.org/10.1515/9783110900095}.

\bibitem{PSU2014} {Paternain, G.P.; Salo, M.; Uhlmann, G. {Tensor tomography: Progress and challenges}. \emph{Chin. Ann. Math. Ser. B} \textbf{2014}, \emph{35}, 399--428.} \url{https://doi.org/10.1007/s11401-014-0834-z}.

\bibitem{Cappuccio2020} Cappuccio, P.; Notaro, V.; Di Ruscio, A.;           Iess, L.; Genova, A.; Durante, D.;      di Stefano, I.; Asmar, S.W.; Ciarcia, S.; Simone, L.  {Report on first inflight data of BepiColombo's Mercury Orbiter Radio Science Experiment}. \emph{IEEE Trans. Aerosp. Electron. Syst.} \textbf{2020}, \emph{56}, 4984--4988. \url{https://doi.org/10.1109/TAES.2020.3008577}.

\bibitem{SilvaRanders2017} Silva, J.E.G.; Maluf, R.V.; Almeida, C.A.S. {A nonlinear dynamics for the scalar field in Randers spacetime}. \emph{Phys. Lett. B} \textbf{2017}, \emph{766}, 263--267. \url{https://doi.org/10.1016/j.physletb.2017.01.025}.

\bibitem{Roslund2024} Roslund, J.D.; Cing\"oz, A.; Lunden, W.D.;             Partridge, G.B.; Kowligy, A.S.; Roller, F.;  Sheredy, D.B.; Skulason, G.E.; Song, J.P.; Abo-Shaeer, J.R.;    et al. {Optical clocks at sea}. \emph{Nature} \textbf{2024}, \emph{628}, 736--740. \url{https://doi.org/10.1038/s41586-024-07225-2}.

\bibitem{Ruby2026} Ruby, A.; Shen, W.-B.; Shaker, A.; Zhang, P.; Wu, K.; Ashry, M.; Shen, Z.   {Sensitivity analysis of gravitational redshift tests using laser time transfer on the Jason-2 Mission}. \emph{Eur. Phys. J. C} \textbf{2026}, \emph{86}, 682. \url{https://doi.org/10.1140/epjc/s10052-026-15897-5}.

\bibitem{Dror2019} Dror, J.A.; Ramani, H.; Trickle, T.; Zurek, K.M. {Pulsar timing probes of primordial black holes and subhalos}. \emph{Phys. Rev. D} \textbf{2019}, \emph{100}, 023003. \url{https://doi.org/10.1103/physrevd.100.023003}.

\bibitem{Ramani2020} Ramani, H.; Trickle, T.; Zurek, K.M. {Observability of dark matter substructure with pulsar timing correlations}. \emph{J. Cosmol. Astropart. Phys.} \textbf{2020}, \emph{2020}, 12, 033. \url{https://doi.org/10.1088/1475-7516/2020/12/033}.

\bibitem{Larchenkova1995} Larchenkova, T.I.; Kopeikin, S.M. {Shapiro effect as a possible cause of the low-frequency pulsar timing noise in globular clusters}. \emph{Astron. Lett.} \textbf{2006}, \emph{32}, 18--28.

\bibitem{Edwards2006} Edwards, R.T.; Hobbs, G.B.; Manchester, R.N. {TEMPO2, a new pulsar timing package---II. The timing model and precision estimates}. \emph{Mon. Not. R. Astron. Soc.} \textbf{2006}, \emph{372}, 1549--1574. \url{https://doi.org/10.1111/j.1365-2966.2006.10870.x}.

\bibitem{DerevPospelov2014} Derevianko, A.; Pospelov, M. {Hunting for topological dark matter with atomic clocks}. \emph{Nat. Phys.} \textbf{2014}, \emph{10}, 933--936. \url{https://doi.org/10.1038/nphys3137}.

\bibitem{Roberts2017} Roberts, B.M.; Blewitt, G.; Dailey, C.;                     Murphy, M.; Pospelov, M.; Rollings, A.;         Sherman, J.; Williams, W.; Derevianko, A.  {Search for domain wall dark matter with atomic clocks on board global positioning system satellites}. \emph{Nat. Commun.} \textbf{2017}, \emph{8}, 1195. \url{https://doi.org/10.1038/s41467-017-01440-4}.

\bibitem{BertottiGiampieri1998} Bertotti, B.; Giampieri, G. {Solar Coronal Plasma in Doppler Measurements}. \emph{Sol. Phys.} \textbf{1998}, \emph{178}, 85--107. \url{https://doi.org/10.1023/a:1004938717700}.

\bibitem{SpacecraftClocks2014} Angélil, R.; Saha, P.; Bondarescu, R.; Jetzer, P.; Schärer, A.; Lundgren, A. {Spacecraft clocks and relativity: Prospects for future satellite missions}. \emph{Phys. Rev. D} \textbf{2014}, \emph{89}, 064067. \url{https://doi.org/10.1103/physrevd.89.064067}.

\bibitem{OpticalClockSpace2021} Derevianko, A.; Gibble, K.; Hollberg, L.;                Newbury, N.R.; Oates, C.; Safronova, M.S.;    Sinclair, L.C.; Yu, N. {Fundamental physics with a state-of-the-art optical clock in space}. \emph{Quantum Sci. Technol.} \textbf{2022}, \emph{7}, 044002. \url{https://doi.org/10.1088/2058-9565/ac7df9}.

\bibitem{TuryshevShao2007} Turyshev, S.G.; Shao, M. {Laser Astrometric Test of Relativity: Science, technology and mission design}. \emph{Int. J. Mod. Phys. D} \textbf{2007}, \emph{16}, 2191--2203. \url{https://doi.org/10.1142/s0218271807011747}.

\bibitem{Appourchaux2008} Appourchaux, T.; Burston, R.; Chen, Y.;     Cruise, M.; Dittus, H.; Foulon, B.;     Gill, P.; Gizon, L.; Klein, H.; Klioner, S.; et al.        {Astrodynamical Space Test of Relativity Using Optical Devices I (ASTROD I): A class-M fundamental physics mission proposal for Cosmic Vision 2015--2025}. \emph{Exp. Astron.} \textbf{2009}, \emph{23}, 491--527. \url{https://doi.org/10.1007/s10686-008-9131-8}.

\bibitem{Christophe2009} Christophe, B.; Andersen, P.H.; Anderson, J.D.;                     Asmar, S.; Bério, P.; Bertolami, O.; Bingham, R.; Bondu, F.; Bouyer, P.; Bremer, S.;     et al. {Odyssey: A solar system mission}. \emph{Exp. Astron.} \textbf{2009}, \emph{23}, 529--547. \url{https://doi.org/10.1007/s10686-008-9084-y}.

\bibitem{Wolf2009} Wolf, P.; Bordé, C.J.; Clairon, A.;                     Duchayne, L.; Landragin, A.; Lemonde, P.; Santarelli, G.; Ertmer, W.; Rasel, E.; Cataliotti, F.S.;      et al. {Quantum physics exploring gravity in the outer solar system: The SAGAS project}. \emph{Exp. Astron.} \textbf{2009}, \emph{23}, 651--687. \url{https://doi.org/10.1007/s10686-008-9118-5}.

\bibitem{Turyshev2008beacon} Turyshev, S.G.; Shao, M.; Girerd, A.; Lane, B. {A search for new physics with the BEACON mission}. \emph{Int. J. Mod. Phys. D} \textbf{2009}, \emph{18}, 1025--1038. \url{https://doi.org/10.1142/S0218271809014893}.

\bibitem{Bahder2003} Bahder, T.B. {Relativity of GPS measurement}. \emph{Phys. Rev. D} \textbf{2003}, \emph{68}, 063005. \url{https://doi.org/10.1103/physrevd.68.063005}.

\bibitem{Becker2013} Becker, W.; Bernhardt, M.G.; Jessner, A. {Autonomous spacecraft navigation with pulsars}. \emph{Acta Futur.} \textbf{2013}, \emph{7}, 11--28.

\bibitem{SEXTANT} NASA Goddard Space Flight Center. {NASA Team First to Demonstrate X-Ray Navigation in Space}. 2018. Available online: \url{https://www.nasa.gov/centers-and-facilities/goddard/nasa-team-first-to-demonstrate-x-ray-navigation-in-space/} (accessed on 12 December 2026).

\end{thebibliography}
\endgroup
\end{document}